\documentclass{iopjournal}
\usepackage{amsmath}
\usepackage{amssymb}
\usepackage[square,comma,numbers,sort&compress]{natbib}
\usepackage{xcolor}

\begin{document}

\articletype{REVIEW} 

\title{Physics-Informed Machine Learning in Spintronics: From Modeling and Inverse Problems to Neuromorphic and Autonomous Systems}

\author{Fengjun Zhuo$^{1,6,*}$\orcid{0000-0001-9984-6329}, Zhenyu Dai$^{2,3,6}$\orcid{0000-0001-6135-7749}, Mengchao Jiang$^{2}$\orcid{0009-0005-1940-0666}, Aurélien Manchon$^{4}$\orcid{0000-0002-4768-293X}, Hongxin Yang$^{1,*}$\orcid{0000-0003-2627-0888}, and Zhenxiang Cheng$^{5,*}$\orcid{0000-0003-4847-2907}}

\affil{$^1$Center for Quantum Matter, School of Physics, Zhejiang University, Hangzhou 310058, China}

\affil{$^2$Department of Physics, University of Houston, Houston, Texas 77204, USA}

\affil{$^3$Vixiv Inc., Cincinnati, Ohio 45236, USA}

\affil{$^4$Aix Marseille University, CNRS, CINAM, Marseille 13288, France}

\affil{$^5$Institute for Superconducting and Electronic Materials (ISEM), University of Wollongong, Wollongong 2500, Australia}

\affil{$^6$These authors contributed equally: Fengjun Zhuo and Zhenyu Dai.}

\affil{$^*$Author to whom any correspondence should be addressed.}

\email{fengjun.zhuo@zju.edu.cn; hongxin.yang@zju.edu.cn; and cheng@uow.edu.au}


\begin{abstract}
Recent advances at the intersection of condensed matter physics and artificial intelligence are opening new directions in spintronics. As magnetic devices approach the nanometer scale, continued scaling is increasingly limited by superparamagnetic instability and Joule heating, posing challenges for conventional magnetic memory technologies and motivating the exploration of more complex magnetic phenomena, including topological spin textures and ultrafast antiferromagnetic dynamics. Traditional numerical methods face growing challenges due to high computational costs and limited capabilities for inverse design. This topical review discusses the integration of Physics-Informed Neural Networks (PINNs) and Scientific Machine Learning (SciML) into spintronic research. Recent developments in differentiable micromagnetics, including NeuralMAG, are discussed together with geometric deep-learning foundation models such as DeepH-pack. These approaches enable efficient discovery of magnetic materials and estimation of Hamiltonian parameters from experimental imaging. Moving from modeling to engineering, the review highlights new approaches to inverse design, in which physics-constrained optimization enables the automated development of spintronic devices, including magnonic logic gates and skyrmion-based storage devices. The review also discusses the use of spintronic devices as neuromorphic hardware platforms for implementing physical neural networks and stochastic solvers such as NeuroPDE. Finally, key challenges including spectral bias and stiff dynamics are discussed, together with future directions such as autonomous laboratories and quantum physics-informed learning.
\end{abstract}

\tableofcontents

\section{Introduction}

Modern information technology is approaching the limits of conventional silicon-based complementary metal-oxide-semiconductor (CMOS) architectures in terms of device scaling and energy efficiency \cite{Wolf2001, dieny-2020, prinz-1998}. As these limits become increasingly evident, the demand for high-speed, non-volatile, and low-power computing continues to grow. Spintronics, which utilizes the spin degree of freedom of electrons in addition to their charge, offers a promising platform for post-Moore electronics \cite{Fert2008, Bader2010, Hoffmann2015, zutic-2004}. 

Since the discovery of giant magnetoresistance (GMR) in the late 1980s \cite{baibich-1988, binasch-1989, mosca-1991, camley-1989, piraux-1994}, spintronics has evolved from magnetic multilayer systems to technologically mature platforms based on magnetic tunnel junctions (MTJs) exhibiting tunneling magnetoresistance (TMR) \cite{miyazaki-1995, moodera-1995, butler-2001, yuasa-2004, parkin-2004, ikeda-2010}. These advances have enabled a wide range of applications, including magnetic random access memory (MRAM) and high-density storage technologies, firmly establishing spintronics as a key component of modern information infrastructure.

The control of magnetization has undergone a major transformation, shifting from magnetic-field-driven switching to current-induced torque mechanisms. Spin-transfer torque (STT), predicted independently by Slonczewski \cite{slonczewski-1996} and Berger \cite{berger-1996}, enabled electrical manipulation of magnetization and has been successfully implemented in commercial MRAM devices \cite{katine-2000, Buhrman-2009, Bhatti-2017, Ikegawa-2020, kent-2015}. More recently, spin–orbit torque (SOT) has gained attention as a high-speed and energy-efficient alternative, exploiting relativistic effects such as the spin Hall and Rashba--Edelstein effects in heavy metals and topological materials \cite{miron-2011, liu-2012, sinova-2015, manchon-2019, shao-2021, ramaswamy-2018}. Additional mechanisms, including voltage-controlled magnetic anisotropy (VCMA), further expand the design space for ultra-low-power spintronic devices \cite{maruyama-2009, shiota-2011, wang-2011, zhu-2012, wang-2013}.

Continued device scaling increasingly depends on the ability to model and engineer complex magnetic materials, including Two-dimensional (2D) van der Waals magnets \cite{burch-2018, gong-2019, huang-2017, gong-2017} and moiré heterostructures \cite{huang-2022, zhuo-2026}. The discovery of intrinsic 2D ferromagnetism is particularly significant, as it circumvents the limitations imposed by the Mermin--Wagner theorem through magnetic anisotropy and symmetry breaking \cite{mermin-1966, Aldea2025}. In parallel, twist angle has become an important tuning parameter in ``twistronics,'' enabling spatial modulation of electronic and magnetic interactions via moiré superlattices \cite{zheng-2022, carr-2017, andrei-2020}. 2D magnetism and its van der Waals heterostructures also provide a useful platform for studying current-induced magnetization switching and the role of spin-orbit and orbital degrees of freedom. Low-dimensional Dirac materials can exhibit unconventional spin--orbit torques \cite{Medina2024}, while reduced crystal symmetry in Janus chromium dichalcogenides can enable field-free switching of perpendicular magnetization \cite{Vojacek2024}. In low-symmetry van der Waals heterostructures, interfacial orbital hybridization can further generate out-of-plane torques through the orbital Rashba--Edelstein effect, providing an orbital-driven mechanism for field-free magnetization switching \cite{Medina2026}. Besides, 2D materials have attracted substantial interest for non-volatile spintronic memories, as atomically smooth interfaces, crystal-symmetry effects, and proximity effects offer opportunities for engineering MRAM devices \cite{Yang2022}. For instance, first-principles calculations predicted that proximity to EuO, a magnetic insulator, can induce spin polarization and an exchange-splitting gap in graphene \cite{Yang2013Proximity}. Therefore, progress toward practical vdW spintronics will require a better understanding of spin transport and relaxation, spin--orbit and magnetic-proximity effects, and the translation of this understanding into scalable MRAM designs and SOT-device integration \cite{Sierra2021, Kurebayashi2022, Roche2024}.

At the same time, topological spin textures such as skyrmions \cite{fert-2013, nagaosa-2013, Fert2017, wiesendanger-2016} and hopfions \cite{kent-2021, khodzhaev-2022}, together with newly identified magnetic phases including altermagnetism \cite{smejkal-2020, smejkal-2022, krempasky-2024, amin-2024, Gao2026}, continue to expand the landscape of spin dynamics. These developments highlight both the richness of modern magnetic systems and the growing complexity of their theoretical description. However, the exponential growth of scientific literature in this field makes it increasingly challenging for individual researchers to uncover hidden connections across disciplinary boundaries. Recent advances in Large Language Models (LLMs) enable the extraction of semantic information to construct concept graphs, revealing relationships that may be overlooked by human researchers and suggesting new research directions \cite{marwitz-2026}. Despite rapid progress, a unified and predictive modeling framework capable of spanning multiple length and time scales remains an open challenge.

As devices shrink to the nanometer regime, traditional computational tools face significant bottlenecks \cite{Abert2019}. Micromagnetic solvers such as OOMMF \cite{donahue-1999}, MuMax3 \cite{vansteenkiste-2014}, Boris \cite{lepadatu-2020}, Fidimag \cite{bisotti-2018}, Spirit \cite{muller-2019} and Vampire \cite{meo-2022} have long served as the theoretical workhorses for spintronics simulations based on the Landau––Lifshitz––Gilbert (LLG) equation \cite{Landau1935, Gilbert2004, Brown1963}. However, their scalability is limited by the evaluation of nonlocal demagnetization fields and by the computational cost of inverse problems, which are often ill-posed and require iterative optimization \cite{garca-cervera-2003, Aster2018}. In addition, there is ongoing discussion regarding the most effective strategies for coupling these models to data-driven approaches and for extending them to multiscale and nonequilibrium regimes. Furthermore, continuum micromagnetic solvers rely on phenomenological parameters and do not, by themselves, resolve the microscopic origins of spin-orbit torque, spin-charge conversion, and orbital torque. These effects arise from the electronic structure and nonequilibrium response of the system and require a microscopic treatment beyond the LLG equation \cite{Medina2026}.

To address these challenges, Scientific machine learning (SciML) and physics-informed neural networks (PINNs) are increasingly being used as powerful computational frameworks \cite{lagaris-1998, Raissi2019, Karniadakis2021, cuomo-2022, lu-2021}. This shift in methodology aligns with the broader ``AI for Science'' paradigm, in which materials-specific transformer architectures help bridge the gap between materials informatics and large-scale data analytics \cite{zhang-2026}. PINNs provide a mesh-free and differentiable approach in which governing physical laws are embedded directly into the loss function through automatic differentiation \cite{baydin-2017, Bolte2020}. Over the past few years, several technical advances have improved their performance for scientific applications. These include convergence analysis \cite{shin-2020, wang-2021}, adaptive activation functions \cite{jagtap-2019}, and methods to mitigate spectral bias, such as Fourier feature embeddings \cite{Tancik2020, Rahaman2019} and Neural Tangent Kernel (NTK) weighting \cite{tan-2023}. Together, these developments have helped establish PINNs as a practical tool for solving scientific problems \cite{sirignano-2018, e-2018, Li2023}. More broadly, machine-learning methods can connect different stages of multiscale modeling, from realistic structural configurations to electronic Hamiltonians and magnetization dynamics. Machine-learning interatomic potentials can be used to generate and sample strained, twisted, defective, and finite-temperature structures, while machine-learned Hamiltonians can provide efficient descriptions of spin-orbit-coupled electronic states. These Hamiltonians can then be combined with microscopic response and transport methods, including Kubo, Kubo--Bastin, Keldysh, and nonequilibrium Green's function approaches, to calculate spin and orbital accumulation and current-induced torques \cite{Vojacek2024, Medina2024, Medina2026}. The resulting torque terms can subsequently be incorporated into atomistic or continuum spin-dynamics models to study magnetization switching \cite{Medina2026, Vojacek2024}.

This report on progress presents the current status of physics-informed magnetism and outlines key directions for future development. It begins with the theoretical foundations of physics-informed magnetism, including the formulation of LLG equation as a constrained optimization problem \cite{Kovacs2022, Schaffer2023}. Advanced modeling architectures are then examined, comparing mesh-free PINN solvers with hybrid differentiable micromagnetics frameworks such as NeuralMAG \cite{NeuralMAG2025} and geometric foundation models including DeepH-pack \cite{DeepH2026, ke-2025}, alongside microscopic electronic-structure and nonequilibrium transport approaches for connecting atomistic Hamiltonians to current-induced torques in 2D and van der Waals heterostructures \cite{Aldea2025, Vojacek2024, Medina2024, Medina2026}. Subsequent sections highlight the application of deep learning to inverse problems, from extracting Hamiltonian parameters from imaging data \cite{Kwon2020, Wang2020}, with particular attention to parameter identifiability, uncertainty quantification, and synthetic-to-experimental domain shifts, to accelerating materials discovery through active learning and autoencoder-based reduced-order modeling \cite{Cao2025, Kovacs2019Latent}. Moving from discovery to engineering, the review explores how differentiable simulators enable the inverse design of anisotropic magnonic logic \cite{InverseMag2021} and the co-design of stochastic MRAM devices for probabilistic computing \cite{Patel2025}. Finally, the convergence of artificial intelligence and physical hardware is considered, including neuromorphic spintronics for in-materio processing \cite{Grollier2020, Borders2019, NeuroPDE2025, Wright2022}, the establishment of standardized performance metrics\cite{kurebayashi-2026}, and the development of adaptive optimization architectures exemplified by the Adaptive Ising Machine\cite{raimondo-2026}. The review concludes with an outlook on autonomous laboratories orchestrated by LLM-driven multi-agent systems and the Model Context Protocol \cite{TopoMAS2024, Chen2025Agentic, Anthropic2024MCP}, together with an assessment of computational costs, reproducibility, and the distinction between demonstrated capabilities and prospective applications.

\section{Theoretical Foundations of Physics-Informed Magnetism}
The application of Scientific Machine Learning (SciML) to spintronics requires a rigorous translation of continuum micromagnetics into the language of optimization \cite{Karniadakis2021}. Methodologically, SciML strategies fall into three main paradigms: topology-optimization-based approaches, data-driven direct inverse design, and forward–inverse hybrid schemes \cite{lin-2026}. Unlike conventional fluid dynamics or structural mechanics, magnetism is governed by a distinct set of physical constraints, including the preservation of magnetization magnitude and the nonlocal nature of dipolar interactions \cite{Abert2019}, as well as material parameters and current-induced torques whose microscopic origins are determined by the electronic structure and nonequilibrium response of the system \cite{Aldea2025, Medina2026}. These features require specialized neural architectures that can incorporate these constraints during training. This section presents the mathematical foundations for modeling magnetization dynamics using Physics-Informed Neural Networks (PINNs) \cite{Raissi2019}, highlighting key areas where implementation strategies remain under active debate.

\subsection{The Landau-Lifshitz-Gilbert (LLG) Equation}
The dynamics of the continuous magnetization vector field $\mathbf{m}(\mathbf{r}, t)$ in a ferromagnet are governed by the LLG equation \cite{Landau1935, Gilbert2004}. For numerical stability, we typically introduce the normalized magnetization $\mathbf{m} = \mathbf{M}/M_s$, where $M_s$ denotes the saturation magnetization. A fundamental constraint in micromagnetics is that the magnitude of the magnetization vector remains constant at every point in space and time, i.e., $|\mathbf{m}(\mathbf{r}, t)| = 1$ \cite{Brown1963}.

The explicit form of the LLG equation, including current-induced torques used in modern spintronic devices, is given by
\begin{equation}
\frac{\partial \mathbf{m}}{\partial t} = - \frac{\gamma_0}{1+\alpha^2} \left( \mathbf{m} \times \mathbf{H}_{\text{eff}} \right) - \frac{\alpha \gamma_0}{1+\alpha^2} \mathbf{m} \times \left( \mathbf{m} \times \mathbf{H}_{\text{eff}} \right) + \mathbf{\tau}_{\text{STT}} + \mathbf{\tau}_{\text{SOT}}
\label{eq:LLG_explicit}
\end{equation}
where $\gamma_0 = \mu_0 \gamma$ is the gyromagnetic ratio and $\alpha$ is the Gilbert damping parameter describing energy dissipation. The first term represents conservative Larmor precession of the magnetic moment around the effective field, while the second term describes magnetization relaxation toward the energy minimum.

The effective magnetic field, $\mathbf{H}_{\text{eff}}$, is the variational derivative of the total magnetic energy density $\mathcal{E}$ with respect to the magnetization, $\mathbf{H}_{\text{eff}} = - \frac{1}{\mu_0 M_s} \frac{\delta \mathcal{E}}{\delta \mathbf{m}}$. The total energy functional includes contributions from Heisenberg exchange ($E_{ex}$), magnetic anisotropy ($E_{an}$), the Dzyaloshinskii-Moriya Interaction ($E_{DMI}$), the Zeeman energy ($E_{ext}$), and the demagnetization energy ($E_{demag}$) \cite{Abert2019}:
\begin{equation}
\mathcal{E} = \int_V \left( A_{\text{ex}} (\nabla \mathbf{m})^2 + K_u (1 - (\mathbf{m} \cdot \mathbf{u})^2) + \mathcal{E}_{\text{DMI}} - \mu_0 M_s \mathbf{m} \cdot \mathbf{H}_{\text{ext}} - \frac{1}{2} \mu_0 M_s \mathbf{m} \cdot \mathbf{H}_{\text{demag}} \right) dV
\label{eq:Energy}
\end{equation}
For chiral spintronics, the term $\mathcal{E}_{\text{DMI}}$ is critical for stabilizing skyrmions and is typically expressed as $D \mathbf{m} \cdot (\nabla \times \mathbf{m})$ for bulk materials or utilizing Lifshitz invariants for interfacial systems \cite{Fert2017}.

\subsection{PINN Formulation for Magnetization Dynamics}
In the PINN framework, we approximate the solution $\mathbf{m}(t, \mathbf{x})$ using a deep neural network $f_{\theta}(t, \mathbf{x})$ parameterized by weights and biases $\theta$ \cite{Raissi2019}. The network takes spatiotemporal coordinates $(t, x, y, z)$ as input and outputs the three magnetization components $(m_x, m_y, m_z)$.

The training process transforms the PDE solution into a multi-objective optimization problem. The composite loss function $\mathcal{L}(\theta)$ is defined as:
\begin{equation}
\mathcal{L}(\theta) = \lambda_{PDE} \mathcal{L}_{PDE} + \lambda_{IC} \mathcal{L}_{IC} + \lambda_{BC} \mathcal{L}_{BC} + \lambda_{norm} \mathcal{L}_{norm}
\end{equation}
where $\lambda_i$ are weighting coefficients that balance the competing objectives.

Using Automatic Differentiation (AD), we can compute exact derivatives of the neural network output with respect to the inputs. The PDE residual $\mathcal{R}_{LLG}$ is evaluated at a set of $N_f$ collocation points randomly sampled within the spatiotemporal domain $\Omega \times [0, T]$:
\begin{equation}
\mathcal{L}_{PDE} = \frac{1}{N_f} \sum_{i=1}^{N_f} \left| \frac{\partial \mathbf{m}}{\partial t}\bigg|_i + \frac{\gamma_0}{1+\alpha^2} \left( \mathbf{m}_i \times \mathbf{H}_{\text{eff}}(\mathbf{m}_i) + \alpha \mathbf{m}_i \times (\mathbf{m}_i \times \mathbf{H}_{\text{eff}}(\mathbf{m}_i)) \right) \right|^2
\end{equation}
A challenge here is the computation of $\mathbf{H}_{\text{eff}}$, specifically the exchange field $\mathbf{H}_{ex} = \frac{2 A_{ex}}{\mu_0 M_s} \nabla^2 \mathbf{m}$, which requires second-order spatial derivatives computed via backpropagation.

\subsection{The Geometric Constraint: Preserving Unit Norm}
A central issue in physics-informed magnetism is enforcing the geometric constraint $|\mathbf{m}|=1$, for which no single approach has emerged as universally optimal. Conventional numerical integrators (e.g., geometric midpoint rule) preserve the constraint $|\mathbf{m}|=1$ by construction. Standard feed-forward neural networks, however, do not guarantee this property. Violating this constraint leads to non-physical changes in the local magnetic moment magnitude, effectively altering the material’s $M_s$.

Two primary strategies have emerged to enforce this constraint in PINNs:
\begin{enumerate}
\item \textbf{Soft Constraints (Penalty Method):} The most common approach is to add a regularization term to the loss function \cite{Kovacs2022}:
\begin{equation}
\mathcal{L}_{norm} = \frac{1}{N_f} \sum_{i=1}^{N_f} \left( |\mathbf{m}(\mathbf{x}_i, t_i)|^2 - 1 \right)^2
\end{equation}
While simple to implement, this method treats the physical validity of the magnet as a ``soft" target, often leading to drift over long integration times.

\item \textbf{Hard Constraints (Coordinate Transformation):} To strictly enforce the constraint, the network can be designed to output spherical coordinates $(\theta, \phi)$ rather than Cartesian components. The magnetization is then reconstructed as $\mathbf{m} = (\sin\theta \cos\phi, \sin\theta \sin\phi, \cos\theta)$. While this satisfies $|\mathbf{m}|=1$ exactly, it introduces coordinate singularities at the poles ($\theta=0, \pi$), which can destabilize training during magnetization reversal. Recent work by Schaffer et al. \cite{Schaffer2023} suggests utilizing a stereographic projection or Cayley transform to map the unconstrained network output to the unit sphere without singularities, providing a robust ``hard" constraint.

\end{enumerate}

\subsection{The Non-Local Demagnetization Field Challenge}
Treating the demagnetization field remains one of the most challenging and actively studied problems in physics-informed magnetism. The ``grand challenge" of computational micromagnetics is the demagnetization field $\mathbf{H}_{\text{demag}}$. Unlike the exchange or anisotropy fields, which are local (depend only on $\mathbf{m}$ and its immediate derivatives), $\mathbf{H}_{\text{demag}}$ arises from long-range dipole-dipole interactions. Mathematically, it is the negative gradient of a magnetostatic potential, $\mathbf{H}_{\text{demag}} = -\nabla \Phi$, which satisfies Poisson’s equation:
\begin{equation}
\nabla^2 \Phi(\mathbf{r}) = \nabla \cdot \mathbf{M}(\mathbf{r}) \quad \text{inside } \Omega, \quad \nabla^2 \Phi(\mathbf{r}) = 0 \quad \text{outside } \Omega
\end{equation}
Traditional solvers compute this via Fast Fourier Transform (FFT) scaling as $O(N \log N)$ or boundary element methods scaling as $O(N^2)$ \cite{Abert2019}.

For a PINN, evaluating $\mathbf{H}_{\text{demag}}$ requires solving an auxiliary PDE simultaneously with the LLG equation. This is typically achieved by introducing a second neural network (or a separate output head) to approximate the potential $\Phi(\mathbf{x})$. The loss function must then be augmented to minimize the Poisson residual:
\begin{equation}
\mathcal{L}_{demag} = \left| \nabla^2 \Phi - \nabla \cdot \mathbf{M} \right|^2_{\Omega} + \text{BCs}
\end{equation}
A significant complication is the boundary condition at infinity ($\Phi \to 0$ as $|\mathbf{r}| \to \infty$). Since PINNs operate on a finite domain, recent approaches utilize Brown’s bounds or energy-minimization formulations \cite{Kovacs2022}. Instead of solving the differential form, the network directly minimizes the magnetostatic energy functional. This variational approach \cite{Schaffer2023} is often more stable for static problems because it avoids explicitly computing the singular kernels associated with the demagnetization tensor. Recent developments extend this idea by combining energy-based formulations with physics-informed neural networks and hard constraint enforcement, enabling efficient magnetostatic field computation on finite domains \cite{schaffer-2025}.

\subsection{The Residual-Error Mismatch and Volume Weighting}
A critical challenge in computational physics is the relationship between residual minimization and solution accuracy. Recent analysis by Zhang et al. \cite{zhang-2025} identifies a significant mismatch in PINN frameworks: small residuals do not necessarily guarantee small iterative errors, which can lead to physically invalid results even when the training loss is low. This issue has become a key limitation of standard PINN formulations.

To mitigate this, hybrid methods such as \cite{song-2024} have been proposed. By weighting equation residuals according to the volume associated with collocation points, these approaches incorporate physical scale information into the loss function. This strategy has been shown to improve performance under non-uniform sampling conditions, which are common in complex magnetic geometries \cite{zhang-2025}. However, it remains an open question how well such methods generalize across different physical systems.

\subsection{Optimization Dynamics: Stiffness and Spectral Bias}
Optimization bottlenecks strongly influence the current status of PINN training. Training a PINN to solve the LLG equation is nontrivial due to the inherent stiffness of the system. The exchange interaction operates on femtosecond timescales and nanometer length scales, whereas demagnetization dynamics and domain wall motion can occur over nanoseconds and micrometers. This multiscale nature produces loss surface with ill-conditioned Hessians, in which gradients associated with stiff ``fast'' modes dominate the optimization process, preventing the network from learning the underlying ``slow’’ physical evolution \cite{wang-2021}.

Furthermore, magnetic textures such as domain walls and skyrmions correspond to high-frequency spatial features. Standard multilayer perceptrons (MLPs) exhibit spectral bias, preferentially learning low-frequency functions \cite{Rahaman2019}. To model sharp magnetic transitions, state-of-the-art implementations employ Fourier feature embeddings \cite{Tancik2020}. These embeddings map input coordinates into a higher-dimensional sinusoidal feature space, $\gamma(\mathbf{v})$, increasing the network’s sensitivity to high-frequency spatial variations intrinsic to nanoscale magnetism. The computational cost of PINNs should be considered separately for training and inference. Training a PINN to resolve stiff magnetization dynamics requires thousands of optimization iterations and can exceed the cost of a conventional solver for a single forward trajectory. Once trained, however, the PINN can be evaluated rapidly and provides parameter gradients that are useful for inverse problems.

\subsection{The Causality Controversy in PINN Training}
A growing debate concerns how to enforce temporal causality in PINN-based spintronic simulations. Standard PINNs minimize the equation residual over the entire time interval simultaneously, which critics argue violates the inherent temporal causality of dynamic systems \cite{wang-2024}. This can lead to non-physical solutions in stiff systems like the LLG equation that are sensitive to initial conditions.

Several strategies have been proposed to address this issue, including temporal weighting of collocation points to prioritize early-time accuracy \cite{wang-2024}, time-segmentation schemes where intervals are solved sequentially \cite{krishnapriyan-2021}, and time-stepping-oriented architectures such as the TSONN framework \cite{cao-2023}, which align optimization with physical time evolution.

For micromagnetic simulations involving mixed timescales, particularly the coexistence of picosecond-scale exchange-driven transients and nanosecond-scale demagnetization dynamics, the TSONN framework appears to be one of the most practical strategies currently available. By reformulating the global LLG residual as a sequence of pseudo-time optimization subproblems, TSONN resolves stiff exchange interactions within inner pseudo-time iterations while the overall simulation advances with a physical time step appropriate for nanosecond-scale precessional relaxation. This dual-time structure can provide improved numerical stability and computational efficiency for multiscale magnetization dynamics compared with purely global temporal-weighting approaches, which may remain susceptible to gradient pathologies during long-duration simulations.

\section{Advanced Modeling Architectures}
While the standard PINN formulation provides a rigorous mathematical basis for mesh-free simulations, applying it directly to large-scale spintronic systems faces challenges in computational efficiency and geometric complexity. To overcome these limitations, the field has evolved toward specialized architectures that combine deep learning with classical numerical methods. This section examines several emerging directions, including differentiable micromagnetics, hybrid physics-informed solvers, data-driven Hamiltonian prediction, large-scale nonequilibrium quantum-transport methods connecting atomistic states to current-induced torques, geometry-adaptive networks, and recent structure-aware multimodal large language models.

\subsection{Differentiable Micromagnetics: The NeuralMAG Framework}
A major shift in computational magnetism is the transition from ``learning the solution’’ (as in standard PINNs) to constructing \emph{differentiable simulators}. A representative example is \textit{NeuralMAG}, introduced by Abert et al. \cite{NeuralMAG2025}. Rather than approximating the magnetization field $\mathbf{m}(t, \mathbf{x})$ directly with a neural network, NeuralMAG implements a fully differentiable micromagnetic solver built on automatic differentiation frameworks such as PyTorch \cite{paszke2019pytorch} and JAX \cite{jax2018github}.

\begin{figure}[h!]
\centering
\includegraphics[width=\textwidth]{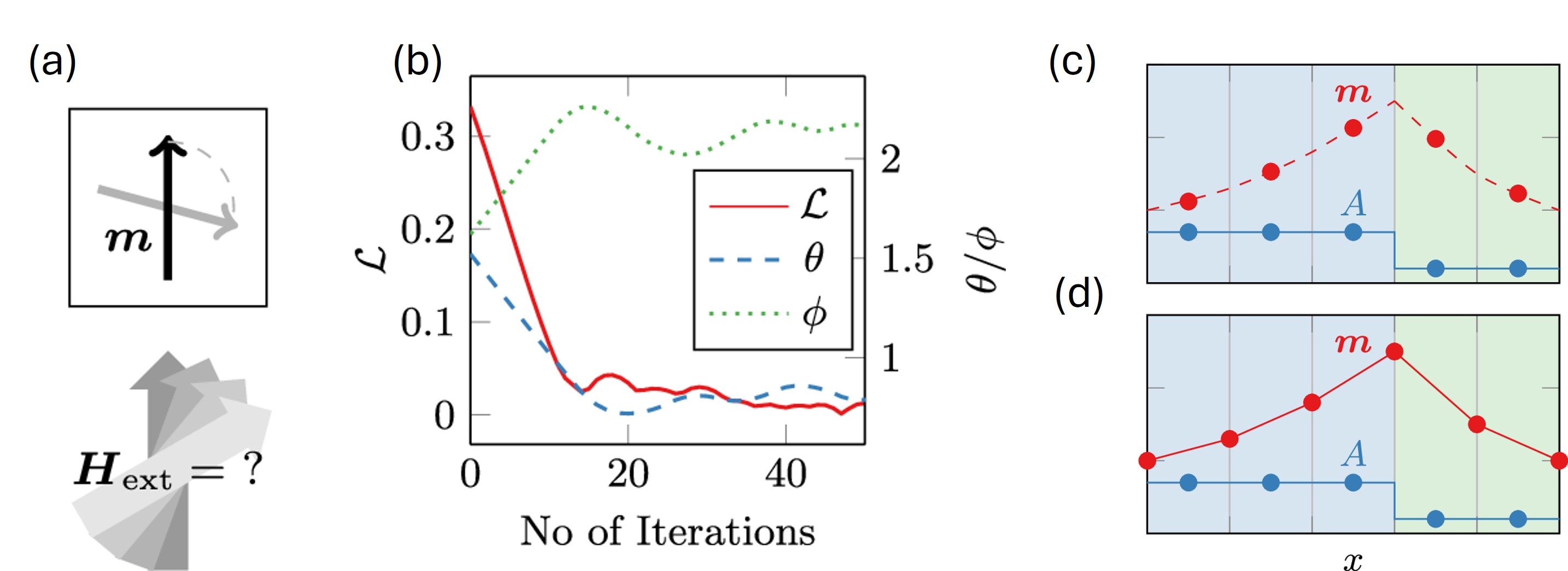}
\caption{\textbf{NeuralMAG}
(a) Inverse micromagnetic problem for optimizing the external field direction to align the magnetization of a single-domain particle in a given direction.
(b) Convergence of the objective function $L$ and the optimized field angles $\theta$ and $\phi$.
Comparison of discretization schemes:
(c) Standard finite-difference discretization of a one-dimensional two-phase magnetic system, where both the material parameter $A$ and magnetization $\mathbf{m}$ are represented by single values per simulation cell.
(d) Finite-element discretization, in which $A$ is approximated as piecewise constant while $\mathbf{m}$ is represented by piecewise affine functions with degrees of freedom at the mesh vertices.
Figure is reproduced with permission from \cite{NeuralMAG2025}. Copyright 2025 Springer Nature.
}
\label{fig:NeuralMAG}
\end{figure}

NeuralMAG employs a hybrid spatial discretization known as the \textit{nodal finite-difference method}. Conventional finite-difference methods (FDM), used in solvers such as OOMMF and Mumax3, define magnetization at cell centers, which can introduce ambiguities at material interfaces. In contrast, finite element methods (FEM) provide geometric flexibility but at higher computational cost. NeuralMAG bridges these approaches by defining magnetization on grid nodes, as shown in Figure~\ref{fig:NeuralMAG}(b), enabling improved treatment of interface conditions while retaining compatibility with efficient tensor operations and FFT-based demagnetization field calculations \cite{NeuralMAG2025}.

The core advantage of this architecture is its ability to solve inverse problems via gradient-based optimization Figure~\ref{fig:NeuralMAG}(a). If we define a scalar loss function $\mathcal{L}$ (e.g., the deviation of a switching trajectory from a target), the gradients with respect to input parameters $\mathbf{p}$ (e.g., damping $\alpha$, anisotropy $K_u$, or device shape) can be computed via backpropagation through the time steps:
\begin{equation}
\frac{\partial \mathcal{L}}{\partial \mathbf{p}} = \sum_{t} \frac{\partial \mathcal{L}}{\partial \mathbf{m}_t} \frac{\partial \mathbf{m}_t}{\partial \mathbf{p}}
\end{equation}
NeuralMAG uses the adjoint method to optimize device geometries and current pulse shapes. This approach is significantly faster than traditional methods, like genetic algorithms or simulated annealing, which rely on non-differentiable solvers.

\subsection{Physics-Aware Energy Minimization and Boundary Handling}
While grid-based methods like NeuralMAG provide computational efficiency for dynamic problems, mesh-free formulations still struggle to accurately handle open boundary conditions for magnetostatic fields.
To address this, Schaffer et al. (2025) proposed a physics-aware machine learning approach that incorporates a \textit{potential splitting ansatz} (Garcia-Cervera and Roma) to reformulate Brown’s energy bounds on a finite domain \cite{schaffer-2025}.

The magnetostatic potential is decomposed into an interior part that satisfies zero Dirichlet conditions and a single-layer potential that shandles boundary jump conditions via integral operators.

A distinguishing feature of this framework is its rigorous enforcement of physical constraints. The unit-norm condition $|\mathbf{m}|=1$ is strictly enforced via the Cayley transform, while essential boundary conditions are embedded using R-functions. By employing an alternating optimization scheme, the approach jointly minimizes the Gibbs free energy and Brown’s magnetostatic energy bounds, providing a direct route to equilibrium states and hysteresis curves without explicit time integration.

\subsection{Foundation Models for Magnetic Hamiltonians: DeepH-pack}
\begin{figure}[h!]
\centering
\includegraphics[width=\textwidth]{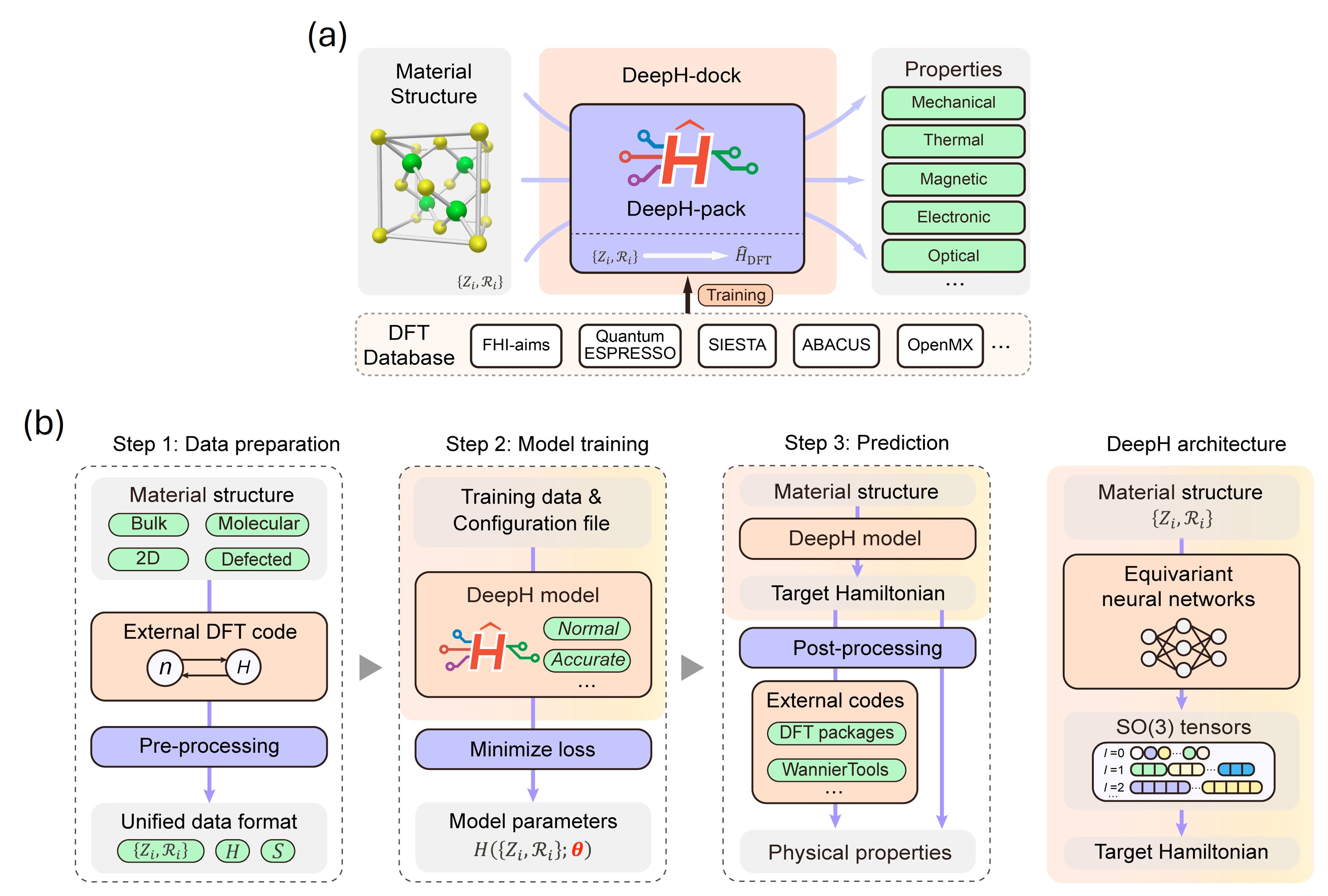}
\caption{\textbf{DeepH-pack}
(a) Overview of the DeepH pipeline. Starting from atomic structures, DeepH-pack predicts DFT Hamiltonians, enabling the evaluation of various material properties. DeepH-dock provides a standardized interface that converts outputs from multiple electronic-structure packages into a unified format for model training and inference.
(b) Detailed workflow of DeepH. Step 1: Data preparation, where atomic structures are processed using external DFT codes and converted into graph-based representations. Step 2: Model training, where DeepH models are optimized by minimizing a loss function to obtain parameters $\theta$. Step 3: Prediction, where trained models infer Hamiltonians for new structures and interface with external tools for post-processing and property evaluation. The right panel illustrates the DeepH architecture, where atomic structures $(Z_i, \mathbf{R}_i)$ are encoded into SO(3)-equivariant representations and mapped to Hamiltonians via inverse Clebsch–Gordan decomposition.
Adapted from \cite{DeepH2026}. Copyright 2026 Author(s), licensed under a Creative Commons Attribution (CC BY) license.
}
\label{fig:DeepH}
\end{figure}
Micromagnetic simulations rely on accurate effective parameters (exchange stiffness $A$, DMI strength $D$) derived from atomic-scale interactions. Traditionally, these are calculated using Density Functional Theory (DFT), which scales as $O(N^3)$ with electron number, limiting its use to small unit cells. The \textit{DeepH-pack} framework, developed by Li et al. \cite{DeepH2026}, represents a foundation model approach to bridge this scale gap, as shown in Figure~\ref{fig:DeepH}(a).

DeepH-pack predicts the DFT Hamiltonian matrix $H_{\text{DFT}}$ directly from atomic configurations, without iteratively solving the Kohn–Sham equations. It employs \textit{E(3)-equivariant graph neural networks} (GNNs), as shown in Figure~\ref{fig:DeepH}(b), ensuring that predicted quantities transform consistently under rotations and other symmetry operations.

For magnetic systems, DeepH-pack explicitly incorporates Spin-Orbit Coupling (SOC) and time-reversal symmetry. The Hamiltonian is decomposed into spin-independent and spin-dependent blocks, allowing the network to learn complex magnetic interactions such as the Dzyaloshinskii-Moriya Interaction (DMI) and magnetocrystalline anisotropy.

A critical capability of DeepH-pack is its transferability. Trained on small magnetic unit cells, it can accurately predict the electronic structure of massive systems, such as twisted moiré superlattices (e.g., twisted bilayer CrI$_3$) containing thousands of atoms. This capability allows researchers to screen for topological magnetic phases and high-order skyrmion lattices in van der Waals heterostructures, overcoming previous computational limits.

Despite these capabilities, moving from predicted Hamiltonian matrix elements to macroscopic observables such as Dzyaloshinskii–Moriya interactions, magnetic anisotropy, and topological spin textures presents additional theoretical and numerical challenges. High fidelity in minimizing matrix-element loss functions does not automatically guarantee accurate spin-transport or torque observables, which can be sensitive to fine electronic-structure features near the Fermi energy \cite{Medina2024}. A rigorous validation pipeline is therefore needed. This includes verifying relativistic band anticrossings, density of states, and Fermi-surface topology. Momentum-resolved spin textures, $\mathbf{s}_n(\mathbf{k}) = \langle \psi_{n\mathbf{k}} | \hat{\boldsymbol{\sigma}} | \psi_{n\mathbf{k}} \rangle$, as well as orbital textures and local or itinerant orbital-angular-momentum contributions, should also be examined \cite{Medina2024, Medina2026}. Berry curvature, torque responses, anomalous Hall and spin Hall conductivities, and their dependence on disorder should be benchmarked against direct first-principles calculations and, where available, experimental measurements. Electronic and spin-texture properties can be compared with spectroscopic measurements such as angle-resolved photoemission. Conductivity and current-induced torque responses can be further validated through transport measurements. To achieve predictive realism, machine-learned Hamiltonians must also be coupled to realistic structural inputs. Rather than relying on idealized, unrelaxed atomic positions, structures can be obtained from machine learning interatomic potentials or reconstructed from microscopy data. This enables the treatment of local strain, atomic reconstruction, and point defects in large-scale moir'e supercells \cite{DeepH2026}.

\subsection{Large-Scale Quantum Transport and Multiscale SOT in 2D Materials}

\begin{figure}[h!]
\centering
\includegraphics[width=\textwidth]{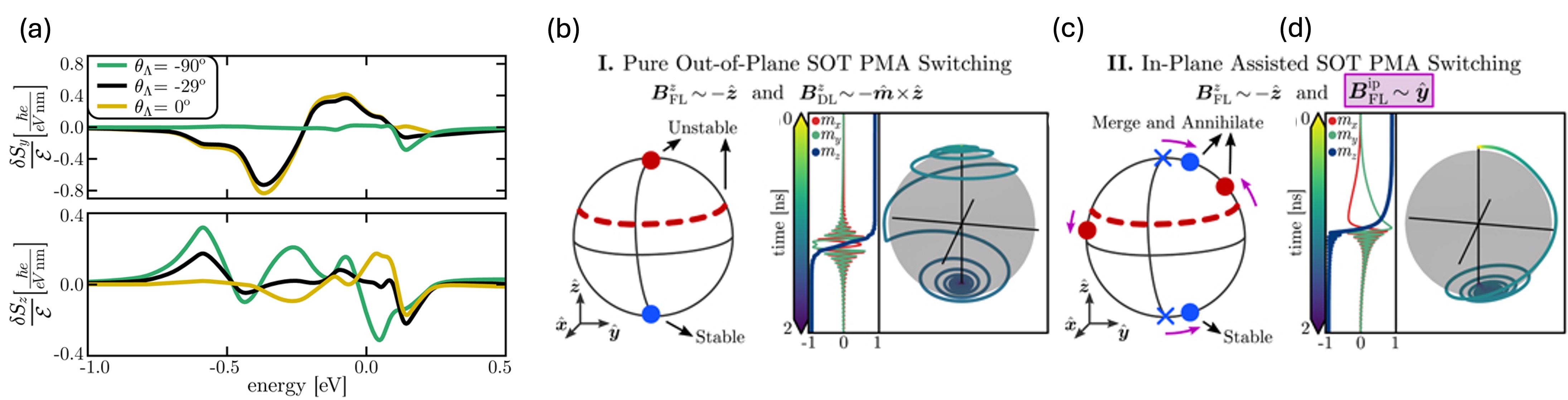}
\caption{Microscopic spin response and current-induced magnetization switching in a low-symmetry van der Waals heterostructure.
(a) Nonequilibrium in-plane ($\delta S_y/\mathcal{E}$) and out-of-plane ($\delta S_z/\mathcal{E}$) spin responses as a function of energy for different orientations of the spin–orbit-coupling field.
(b) Regime I: Pure out-of-plane spin–orbit-torque (SOT) switching of perpendicular magnetic anisotropy (PMA).
(c)(d) Regime II: In-plane-assisted SOT switching, illustrating the fixed-point collision and annihilation on the unit sphere and the corresponding magnetization trajectories and time-dependent dynamics. 
Adapted from ~\cite{Medina2026} with permission. Copyright 2026 Author(s), licensed under a Creative Commons Attribution (CC BY) license.}
\label{fig:quantum_transport_SOT}
\end{figure}

The transition from atomistic Hamiltonians to experimentally measurable spin–orbit torque (SOT), spin–charge interconversion, and orbital torque remains a challenge in computational spintronics. Continuum micromagnetic models can incorporate SOT through phenomenological torque coefficients, but they do not determine the microscopic origin of these torques from the underlying electronic structure. Microscopic electronic-structure and nonequilibrium-response calculations can instead connect current-induced spin and orbital accumulation to magnetization dynamics. This connection is particularly relevant for two-dimensional (2D) and van der Waals (vdW) materials, where reduced symmetries and strong interfacial hybridization can produce unconventional spin and orbital responses.

 Due\~{n}as \textit{et al.} performed a Kubo--Bastin framework to calculate nonequilibrium spin and orbital angular-momentum responses in a low-symmetry vdW heterostructure \cite{Medina2026}. The calculated nonequilibrium spin densities for different orientations of the spin--orbit-coupling field are shown in Fig.~\ref{fig:quantum_transport_SOT}(a). These microscopic responses are then related to current-induced torques that drive the magnetization dynamics. The resulting current-driven magnetization trajectories and field-free PMA switching are illustrated in Fig.~\ref{fig:quantum_transport_SOT}(b) for pure out-of-plane torques and in Fig.~\ref{fig:quantum_transport_SOT}(c)(d) for in-plane-assisted switching. These results illustrate the connection between nonequilibrium electronic response and magnetization dynamics without treating the torque solely as a phenomenological parameter. In a separate study, Due\~{n}as \textit{et al.} studied unconventional SOTs in low-dimensional Dirac materials using a real-space Kubo formalism \cite{Medina2024}. Voj\'{a}\u{c}ek \textit{et al.} investigated field-free SOT switching in Janus chromium dichalcogenides \cite{Vojacek2024}. Together, these studies illustrate how microscopic calculations can clarify the origins of current-induced torques in low-dimensional magnetic systems.

For realistic device structures, the same approach must also account for structural disorder and spatial inhomogeneity. Machine-learning interatomic potentials enable structural sampling and relaxation for such systems, while machine-learned Hamiltonians describe the electronic structure. Recent reviews of data-driven twistronics discuss these methods alongside automated characterization of moiré materials \cite{esmaeilzadeh-2026}. These Hamiltonians could then be combined with scalable real-space quantum-transport methods to calculate spin and orbital responses in systems that are difficult to model using conventional first-principles calculations. The resulting microscopic torque responses can subsequently be incorporated into atomistic spin-dynamics or micromagnetic models to study magnetization switching.

Such a multiscale approach could extend microscopic studies of SOT and orbital-torque mechanisms to larger and more structurally complex 2D and vdW systems while retaining a connection to their underlying electronic structure.

\subsection{Handling Irregular Geometries: PhyGeoNet}

\begin{figure}[h!]
\centering
\includegraphics[width=\textwidth]{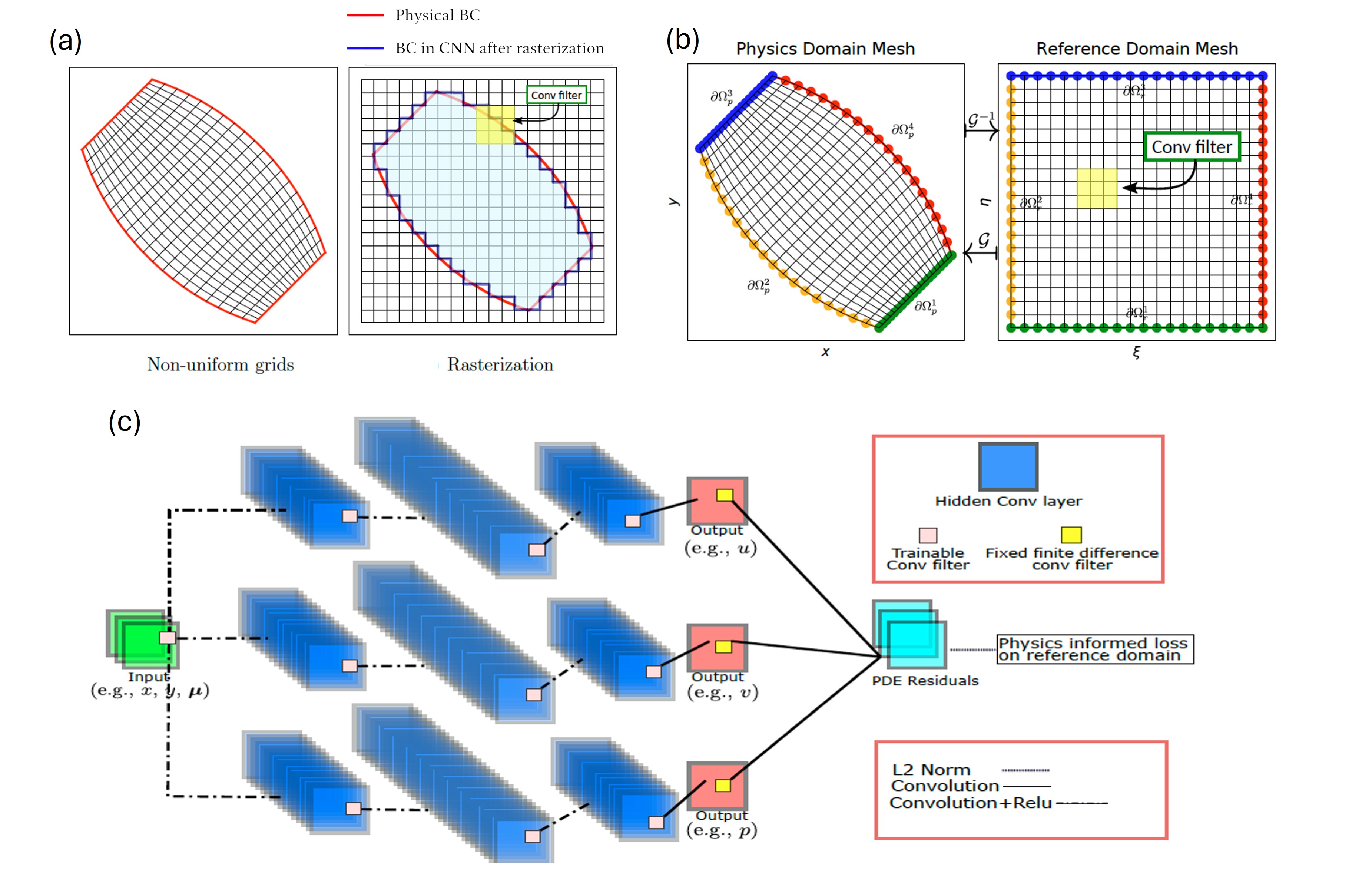}
\caption{Limitations of convolutional neural networks (CNNs) on irregular domains and their reformulation via coordinate mapping.
(a) Rasterization of irregular geometries introduces boundary approximation errors.
(b) Mapping between the physical domain and a regular reference domain enables consistent convolution operations.
(c) CNN architecture defined on the reference domain with physics-informed loss functions.
Figure is reproduced with permission from \cite{PhyGeoNet2021}. Copyright 2021 Elsevier.}
\label{fig:PhyGeoNet}
\end{figure}

While NeuralMAG handles regular grids efficiently, modeling curved nanostructures (e.g., varying-width nanowires or circular dots) with rectangular grids introduces “staircase” artifacts that can artificially pin magnetic domain walls. \textit{PhyGeoNet} (Physics-Informed Geometry-Adaptive Network) addresses this by introducing a learnable coordinate transformation \cite{PhyGeoNet2021}, mapping physical domains to reference meshes as shown in Figure~\ref{fig:PhyGeoNet}(a)(b).

PhyGeoNet maps the irregular physical domain $\Omega_{phy}$ to a regular rectangular reference domain $\Omega_{ref}$ via an elliptic coordinate system. A Convolutional Neural Network (CNN) solves the PDE on the regular $\Omega_{ref}$, while the physics constraints are evaluated on $\Omega_{phy}$ by transforming gradients using the Jacobian of the mapping $J = \partial(x,y)/\partial(\xi, \eta)$,following the network structure in Figure~\ref{fig:PhyGeoNet}(c)
\begin{equation}
\frac{\partial \mathbf{m}}{\partial x} = \frac{1}{\det(J)} \left( \frac{\partial y}{\partial \eta} \frac{\partial \mathbf{m}}{\partial \xi} - \frac{\partial y}{\partial \xi} \frac{\partial \mathbf{m}}{\partial \eta} \right)
\end{equation}
This approach combines the computational efficiency of CNNs (on structured grids) with the geometric flexibility of FEM, making it ideal for optimizing the shape of spintronic sensors and logic gates \cite{PhyGeoNet2021}.

\subsection{Optimization Strategy: PINNs vs. Extreme Learning Machines}
A notable methodological divergence has emerged in training strategy. Standard PINNs rely on iterative gradient-based optimization of all network parameters, which can be computationally expensive for stiff or multiscale systems. In contrast, recent work has explored Extreme Learning Machines (ELMs) for micromagnetic energy minimization \cite{schaffer-2025}. In ELMs, hidden layer weights are fixed and randomly initialized, reducing training to a linear least-squares problem over the output layer.

This approach offers substantial speedups for static problems, such as computing hysteresis curves, where ELM-based methods have demonstrated competitive accuracy with significantly reduced training time. However, it remains unclear whether such shallow architectures can capture the complex, nonlinear trajectories associated with spin-current-driven dynamics.

\subsection{Multimodal Modular LLMs: The MatterChat Architecture}
A critical challenge in applying LLMs to spintronics lies in incorporating full-resolution atomic structures. Conventional approaches typically rely on text-based representations, such as Crystallographic Information Files (CIF) \cite{antunes-2024}, which encode unit cell parameters, atomic coordinates, and symmetry information. However, these representations often fail to capture complex three-dimensional spatial relationships and local atomic environments. To address this limitation, Tang et al.~\cite{tang-2026} introduced \textit{MatterChat}, a structure-aware multimodal Large Language Model (M-LLM) that integrates atomic structure data with natural language. Unlike conventional LLMs, this framework combines graph-based material representations with textual inputs, enabling reasoning grounded in physical structure rather than purely linguistic patterns.

\begin{figure}[h!]
\centering
\includegraphics[width=\textwidth]{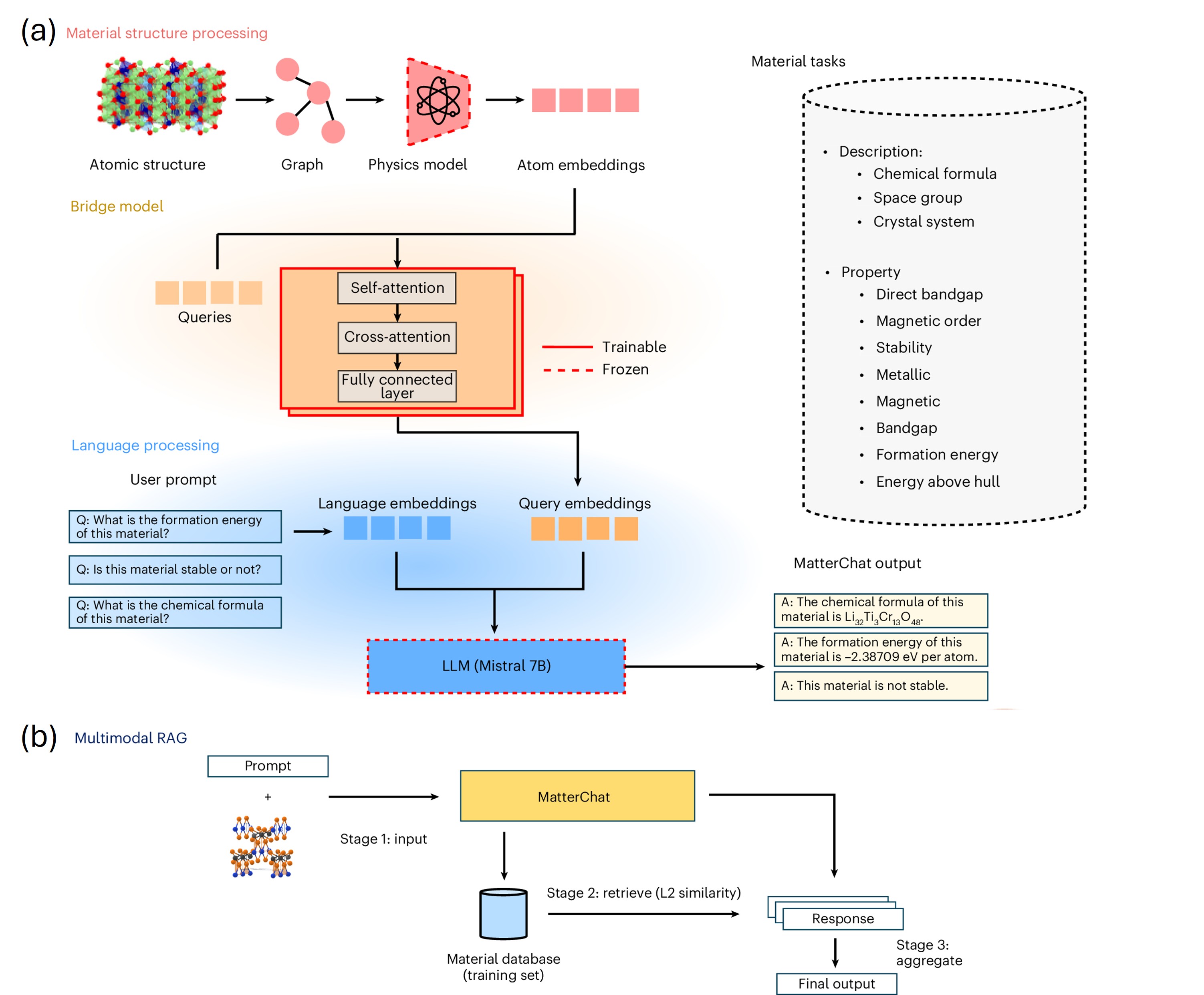}
\caption{\textbf{MatterChat Multimodal Architecture.} (a) The bridge model architecture features 32 trainable query vectors interacting with atom embeddings through alternating self-attention and cross-attention to align structural data with linguistic space. (b) The multimodal Retrieval-Augmented Generation (RAG) mechanism retrieves contextually relevant samples from a training pool via $L_2$ similarity of structural embeddings to aggregate and enhance final property predictions. Adapted from \cite{tang-2026}. Copyright 2026 Author(s), licensed under a Creative Commons Attribution (CC BY) license.}
\label{fig:MatterChat}
\end{figure}

As illustrated in Fig.~\ref{fig:MatterChat}, MatterChat adopts a modular three-branch architecture. The material branch encodes atomic structures as graphs using pretrained machine learning interatomic potential (MLIP) models, such as CHGNet \cite{deng-2023} or MACE \cite{batatia-2022}, producing embeddings that capture local bonding environments and symmetry information. The language branch uses the Mistral 7B transformer \cite{jiang-2023} as its backbone to process textual queries and generate semantic embeddings. The two modalities are connected through a bridge model, which aligns structural and linguistic representations using 32 trainable query vectors and an alternating self-attention and cross-attention mechanism. During training, the model optimizes a composite objective,
\begin{equation}
\mathcal{L}_{\text{total}} = \mathcal{L}_{\text{correlation}} + \mathcal{L}_{\text{prediction}} + \mathcal{L}_{\text{association}},
\end{equation}
ensuring consistency between structure and text embeddings while maintaining predictive accuracy.

To further improve robustness, MatterChat incorporates a multimodal Retrieval-Augmented Generation (RAG) strategy \cite{lewis-2020}. At inference time, it retrieves structurally similar materials based on embedding similarity and aggregates their predictions to refine the final output. This mechanism enhances stability and improves quantitative performance.

Overall, MatterChat provides a unified framework that integrates structural representation learning with language-based reasoning. It performs strongly across a range of material property prediction tasks, including magnetic behavior and ordering, while preserving key structural information from atomic configurations.

While multimodal architectures such as MatterChat connect atomistic structural representations to language-based reasoning, their role in the broader computational spintronics pipeline should be assessed against their current capabilities and limitations. AI tools for materials discovery can support several functions, including (i) literature mining and semantic concept extraction \cite{marwitz-2026}, (ii) workflow orchestration and task automation, (iii) autonomous laboratory experimentation, and (iv) predictive materials modeling. MatterChat primarily integrates atomistic structural representations with language-based property prediction, structural analysis, and scientific reasoning. Its architecture combines pretrained materials encoders, such as CHGNet or MACE, with a pretrained language model through a trainable bridging module. However, the authors note that successful property prediction may partly reflect learned correlations rather than a fully interpretable internalization of structural concepts. The model also struggles with high-precision numerical prediction and remains susceptible to hallucinations when language priors outweigh structural information. These limitations matter most when extending language-based models to unexplored chemical or magnetic systems, where reliable extrapolation is not guaranteed. Consequently, LLM-assisted materials discovery should be coupled with appropriate physical validation, uncertainty assessment, and careful tracking of data provenance and model applicability before incorporating candidate materials into first-principles, quantum-transport, or micromagnetic workflows. Reproducible validation and human oversight remain important when using such models to guide downstream materials selection or experimental decisions.

\section{Inverse Problems and Material Discovery}
The traditional workflow in computational magnetism is deductive, where a set of material parameters such as exchange stiffness $A$, DMI strength $D$ and anisotropy $K$ are given to simulate the resulting magnetic configuration $\mathbf{m}(\mathbf{r})$. However, the key challenge in experimental spintronics is often inductive, requiring the determination of underlying interactions from an observed magnetic texture. This is an ill-posed inverse problem where SciML can outperform conventional fitting methods, but parameter identifiability, non-uniqueness, and predictive uncertainty must still be carefully assessed for reliable physical interpretation.

\begin{figure*}[h!]
    \centering
    \includegraphics[width=\textwidth]{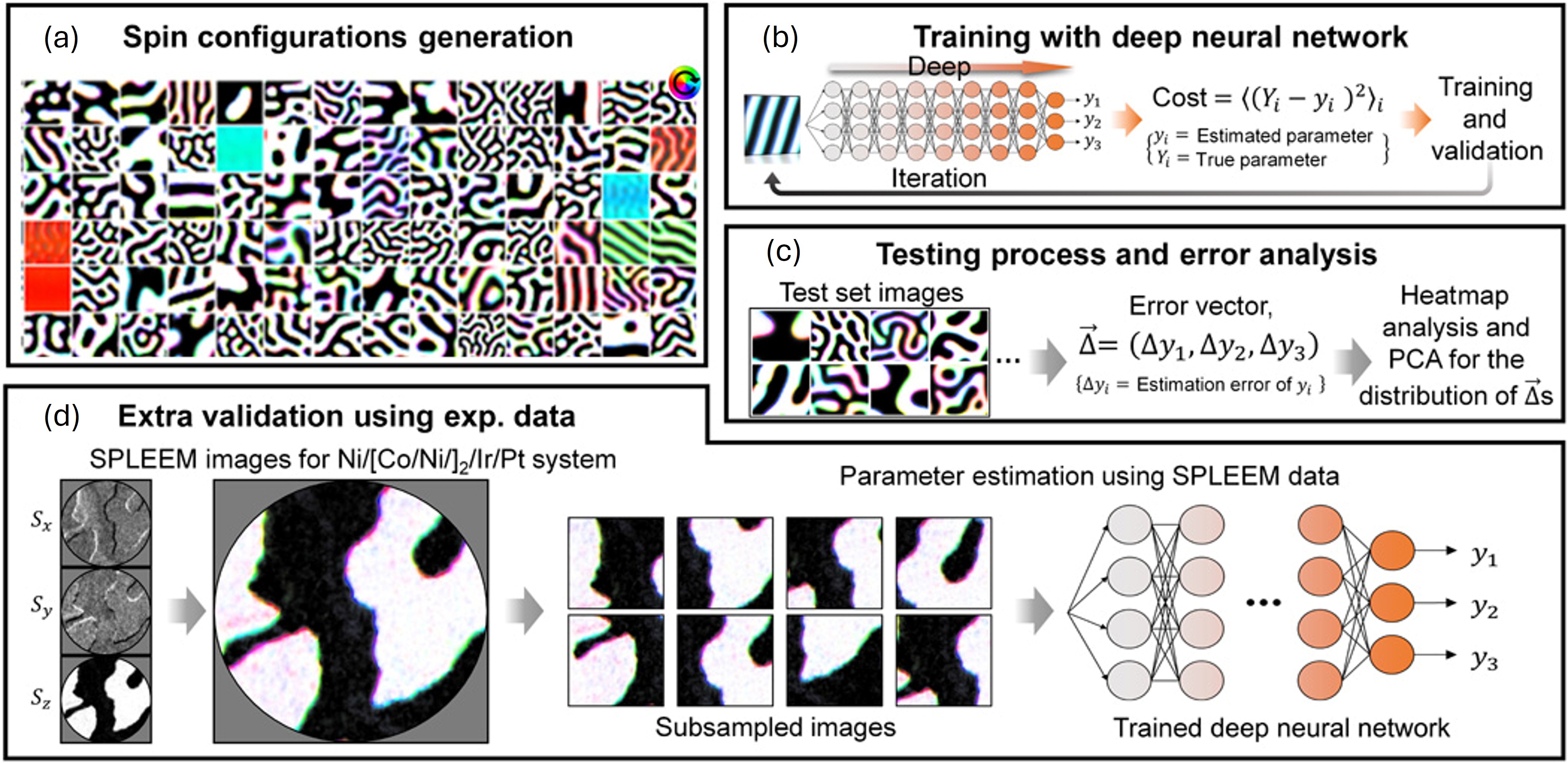}
    \caption{Workflow for data generation, model training, and validation in learning magnetic spin configurations. 
    (a) Generation of spin configurations using simulated annealing, where colors represent in-plane magnetization directions and grayscale encodes out-of-plane components. 
    (b) Training procedure of a deep neural network to predict physical parameters from spin textures. 
    (c) Testing and error analysis, including evaluation on unseen samples and statistical characterization of prediction errors. 
    (d) Validation using experimental SPLEEM images, where subsampled magnetic domain patterns are used as inputs for parameter estimation. 
    Figure is reproduced with permission from \cite{Kwon2020}. Copyright 2020 Science.}
    \label{fig:spin_cnn}
\end{figure*}

\subsection{Hamiltonian Parameter Estimation from Imaging}
Quantitative extraction of Hamiltonian parameters from experimental images is critical for characterizing novel magnetic materials. Techniques such as Spin-Polarized Low-Energy Electron Microscopy (SPLEEM) and Lorentz Transmission Electron Microscopy (L-TEM) provide high-resolution observations of magnetic textures. However, mapping these patterns back to intrinsic parameters is nontrivial due to the nonlinear relationship between the Hamiltonian and the resulting spin configurations.

Deep learning frameworks, specifically Convolutional Neural Networks (CNNs) \cite{726791, 10.1145/3065386}, have been successfully deployed to solve this inverse mapping $\mathcal{F}: \text{Image} \to \{\beta, D, K\}$. As shown in Figure ~\ref{fig:spin_cnn}, Kwon et al. \cite{Kwon2020} demonstrated a CNN trained on a large dataset of results from Monte Carlo simulations generated via the Heisenberg Hamiltonian:

\begin{equation}
\mathcal{H} = -J\sum_{\langle i,j \rangle} \vec{S}_i \cdot \vec{S}_j - \sum_{\langle i,j \rangle} \vec{\beta}_{ij} \cdot (\vec{S}_i \times \vec{S}_j) - D_{\mathrm{dipole}} \sum_{i<j} \frac{\vec{S}_i \cdot \vec{S}_j - 3(\vec{S}_i \cdot \vec{r}_{ij})(\vec{S}_j \cdot \vec{r}_{ij})}{r_{ij}^3} - K \sum_i (S_i^z)^2
\end{equation}

Principal Component Analysis (PCA) of the error vectors revealed that the network spontaneously identified the effective anisotropy ($K_{eff} = K - 2\pi D_{\mathrm{dipole}}$) as the governing physical parameter for out-of-plane domain morphology. The analysis showed that estimation errors in the perpendicular magnetic anisotropy ($K$) were systematically compensated by adjustments in the dipolar interaction ($D_{\mathrm{dipole}}$) to preserve $K_{eff}$. This behavior highlights a key limitation in inverse modeling: parameter identifiability. Multiple combinations of physical parameters can produce similar magnetic textures, making it difficult to recover individual interaction strengths from static imaging data alone uniquely. Addressing this ambiguity may require additional constraints, such as time-resolved measurements or multi-modal experimental inputs.

\begin{figure*}[h!]
    \centering
    \includegraphics[width=\textwidth]{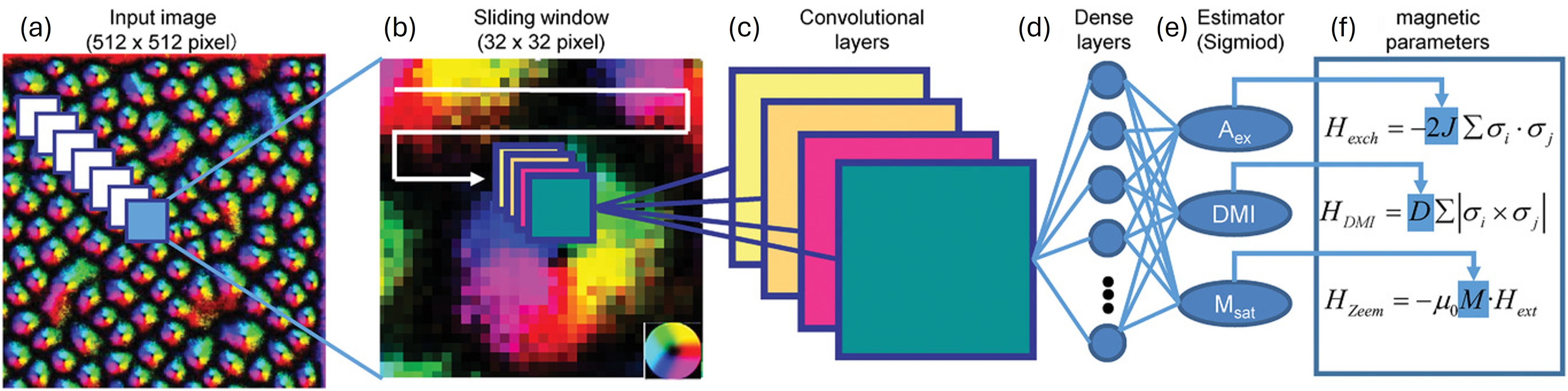}
    \caption{Convolutional neural network for estimating magnetic parameters from spin configurations. 
    (a) Input spin-configuration images, where each pixel represents a spin and color encodes its orientation. Sliding-window sampling increases the number of training samples. 
    (b) Extracted patches are fed into a deep neural network. 
    (c) Convolutional layers for feature extraction. 
    (d) Fully connected layers for nonlinear mapping. 
    (e) Output layer with sigmoid activation for continuous parameter estimation. 
    (f) Predicted magnetic parameters, including exchange stiffness $A_{\mathrm{ex}}$, DMI, and saturation magnetization $M_{\mathrm{sat}}$. Figure is reproduced from \cite{Wang2020}. Copyright 2020 Author(s), licensed under a Creative Commons Attribution (CC BY) license.}
    \label{fig:spin_cnn_2}
\end{figure*}

Subsequently, Wang et al. \cite{Wang2020} applied a similar approach to a continuous micromagnetic framework, mapping images to $\{A_{ex}, DMI, M_{sat}\}$ through the sliding window technique illustrated in Figure~\ref{fig:spin_cnn_2}. By utilizing an overlapping sliding window for data augmentation, they successfully extracted the exchange stiffness ($A_{ex}$), DMI, and saturation magnetization ($M_{sat}$) from experimental Lorentz Transmission Electron Microscopy (L-TEM) images of FeGe and FeGe$_{0.5}$Si$_{0.5}$.

Despite these promising demonstrations, neural networks should not be assumed to determine the underlying Hamiltonian parameters from magnetic images uniquely. Different parameter combinations can produce similar magnetic structures, leading to correlated or poorly constrained parameter estimates \cite{Kwon2020}. Kwon \textit{et al.}, for example, found strong correlations between the estimated anisotropy and dipolar interaction and showed that the effective anisotropy was the dominant quantity governing the observed domain structures. Deterministic regression models that provide only point estimates can obscure this parameter non-uniqueness. Uncertainty quantification (UQ) is therefore important for assessing the reliability of inferred parameters \cite{Kaipio2006, Abdar2021}. Bayesian neural networks can represent uncertainty through probabilistic parameter or predictive distributions, while deep ensembles provide a simpler approach for estimating predictive uncertainty \cite{Lakshminarayanan2017}. In magnetic inverse problems, such uncertainty estimates can help distinguish well-constrained parameter estimates from cases where multiple parameter combinations are consistent with the observed data. The reliability of these estimates should also be evaluated under simulation-to-experiment domain shifts, since differences between simulated and experimental images can affect the inferred parameters.

A related challenge is the synthetic-to-experimental domain shift. Neural networks are typically trained on simulated magnetic configurations, whereas experimental images contain measurement-specific effects that are difficult to reproduce in simulations. These differences can arise from the imaging process itself. For example, nitrogen-vacancy (NV) center magnetometry measures the stray magnetic field at a finite distance from the sample, so the measured signal depends on the sensor--sample geometry \cite{Thiel2019}. In magnetic force microscopy (MFM), interactions between the magnetic probe and sample can perturb the magnetic configuration, leading to changes in domain and skyrmion structures during imaging \cite{Casiraghi2019}. Idealized micromagnetic or atomistic simulations may not capture these effects, which can introduce discrepancies between simulated and experimental images. Physics-informed noise models, instrument-aware data augmentation, and domain adaptation can improve the reliability of neural-network predictions on experimental data.

Static real-space imaging alone generally cannot fully resolve the parameter degeneracies in complex magnetic Hamiltonians. Additional constraints can be obtained by combining static magnetic textures with complementary dynamical, spectroscopic, and transport measurements. Time-resolved measurements, such as time-resolved magneto-optical Kerr effect (TR-MOKE) and pump--probe X-ray microscopy, provide access to magnetization dynamics that are not available from static images. For example, time-resolved X-ray microscopy has been used to measure current-driven skyrmion trajectories and velocities, providing dynamical information that cannot be obtained from static measurements alone \cite{Litzius2017}. Spectroscopic methods, including ferromagnetic resonance (FMR) and Brillouin light scattering (BLS), provide complementary information on magnetic dynamics and spin-wave dispersion. In particular, BLS can determine DMI from nonreciprocal spin-wave dispersion, while exchange stiffness $A_{\text{ex}}$ can be extracted from the wave-vector dependence of spin-wave modes \cite{Nembach2015,Cho2015}. Transport measurements, including spin Hall magnetoresistance (SMR) and spin-torque ferromagnetic resonance (ST-FMR), can provide additional constraints on spin--charge conversion and current-induced spin torques. Incorporating these complementary measurements into a multi-objective physics-informed framework could improve parameter identifiability and provide more rigorous validation of the inferred magnetic interactions.

\subsection{Active Learning for Accelerated Material Discovery}
Beyond characterization, machine learning is increasingly used to guide the discovery of new magnetic materials. The combinatorial space of candidate systems is extremely large, making exhaustive Density Functional Theory (DFT) calculations computationally prohibitive \cite{Cao2025}. \textbf{Active learning (AL)} \cite{Cohn1996, Gubernatis2018} addresses this challenge by iteratively selecting the most informative samples for evaluation, thereby reducing the number of required high-fidelity calculations.

\begin{figure*}[h!]
    \centering
    \includegraphics[width=\textwidth]{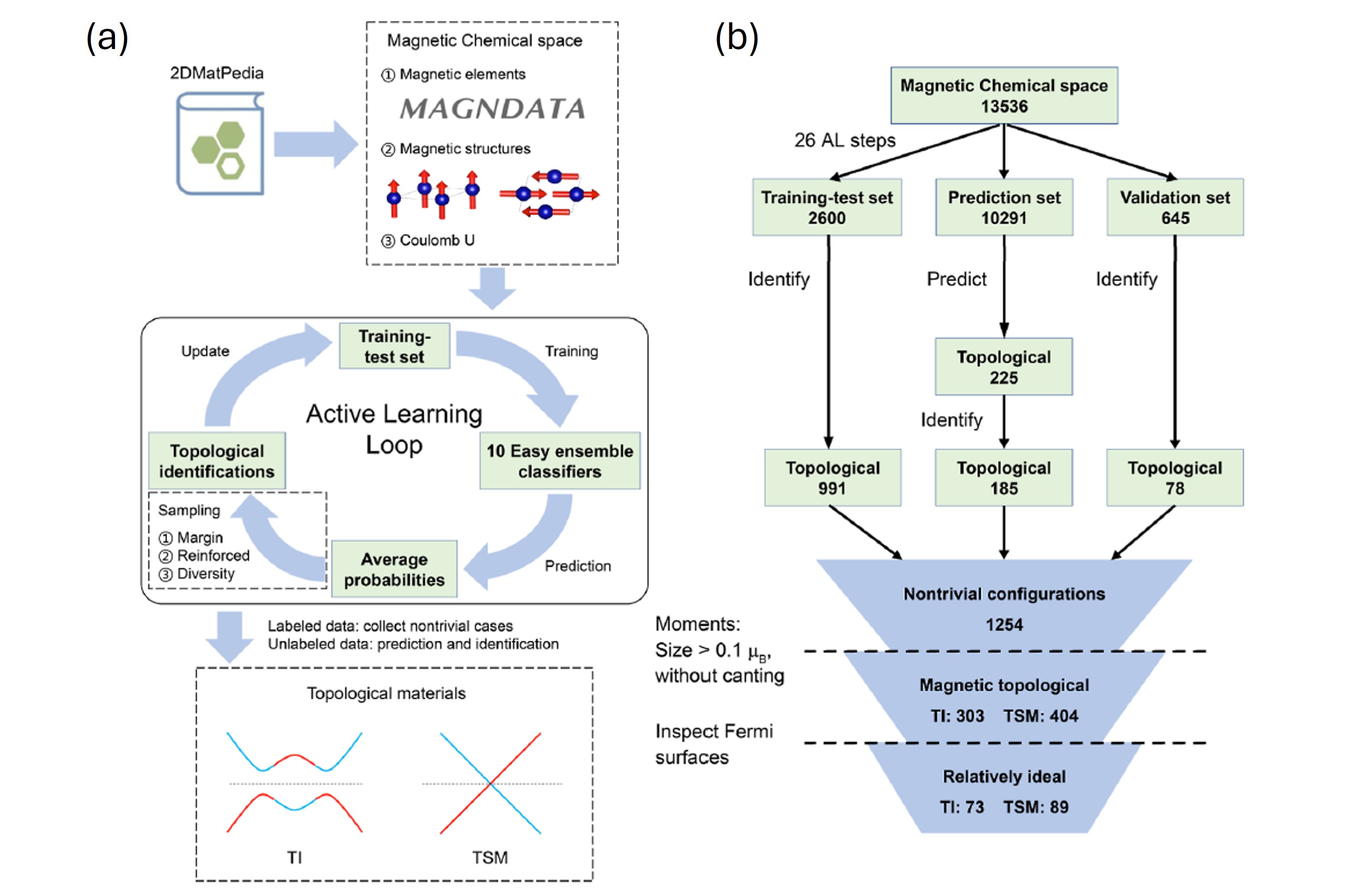}
    \caption{Active learning (AL) framework for discovering two-dimensional magnetic topological materials. 
    (a) Workflow of the AL framework. The top panel illustrates the construction of the magnetic chemical space (MCS) from databases and magnetic descriptors. The middle panel shows the iterative AL loop, where training data are updated using ensemble classifiers and sampling strategies. The bottom panel presents the identification of nontrivial topological materials from labeled and unlabeled configurations. 
    (b) Distribution of configurations throughout the workflow. Green boxes correspond to stages within the AL framework in (a), while blue inverted trapezoids represent subsequent filtering and screening processes leading to candidate topological materials. 
    Figure is reproduced with permission from \cite{Cao2025}. Copyright 2025 American Chemical Society.}
    \label{fig:al_framework}
\end{figure*}
Cao et al. \cite{Cao2025} demonstrated an AL framework, shown in Figure~\ref{fig:al_framework}, to explore a design space of 13,536 configurations derived from 2,265 candidate 2D magnetic materials. The workflow employed an ensemble of classifiers with adaptive sampling strategies to handle imbalanced datasets and efficiently identify promising candidates. The framework identified \textbf{CoO$_2$} as a material exhibiting multiple topological phases, including a transition from a topological semimetal phase under ferromagnetic ordering to a topological insulator phase under antiferromagnetic ordering. These predictions were validated using high accuracy DFT calculations, demonstrating the ability of AL to efficiently navigate complex phase diagrams while significantly reducing computational cost, particularly when adaptive sampling strategies are used to balance exploration of the design space with exploitation of promising candidates.

\subsection{Nonlinear Dimensionality Reduction and Reduced-Order Modeling}
Micromagnetic simulations typically involve millions of degrees of freedom. However, the essential physics of coherent structures like skyrmions or domain walls often resides on a much lower-dimensional manifold. \textbf{Autoencoders} (AEs) are unsupervised neural networks designed to learn this compression map $\mathbf{z} = E(\mathbf{m})$ and reconstruction $\mathbf{m} \approx D(\mathbf{z})$, where $\mathbf{z}$ is a low-dimensional latent vector \cite{Rumelhart1986, Goodfellow2016}.

\begin{figure*}[h!]
    \centering
    \includegraphics[width=\textwidth]{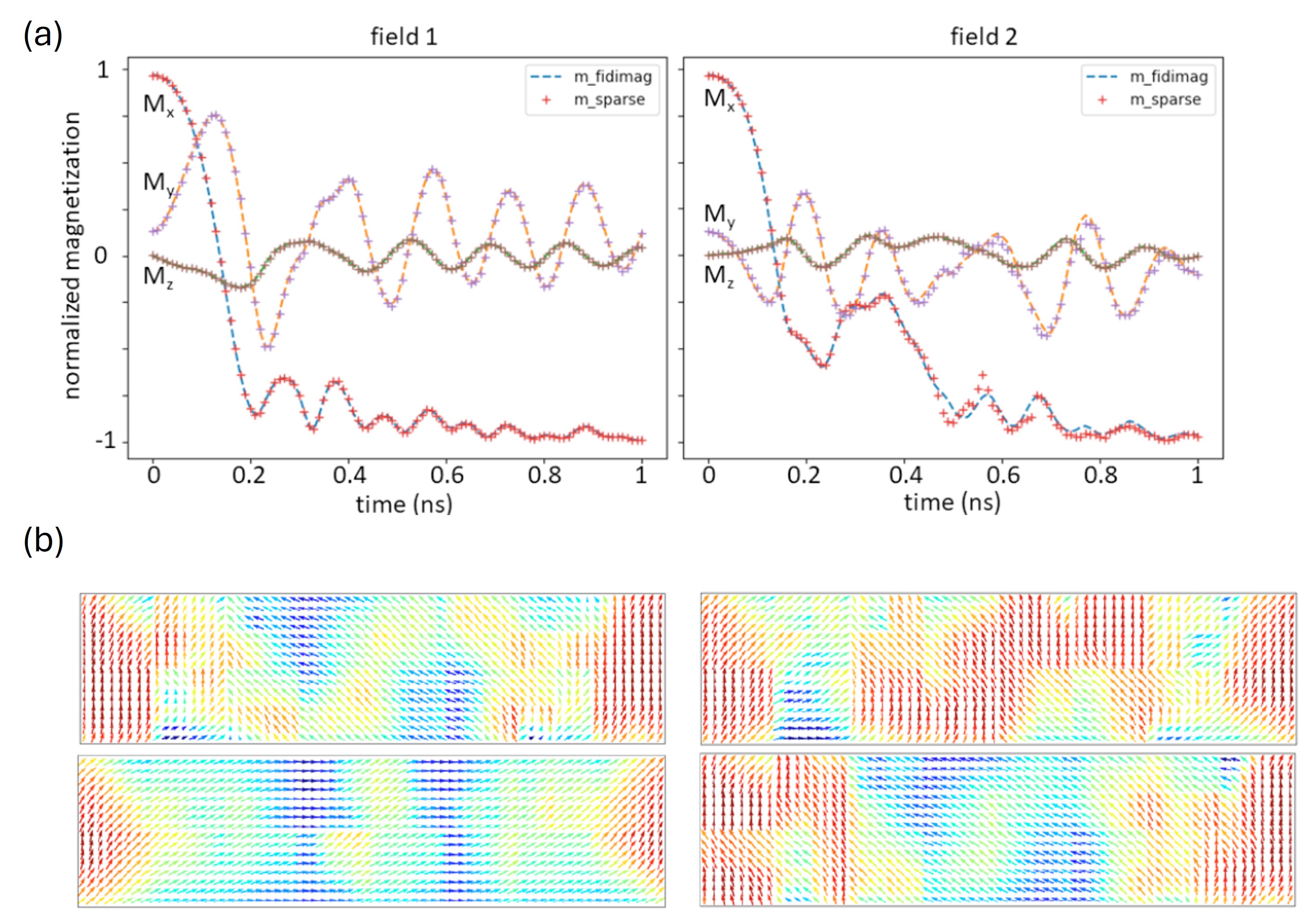}
    \caption{ (a) Time evolution of the spatially integrated magnetization components $M_x$, $M_y$, and $M_z$ under two external field conditions. Dashed lines denote micromagnetic simulation results, while markers indicate reconstructed signals obtained after encoding and decoding. 
    (b) Examples of magnetization patterns represented in the latent space. Each panel shows a reconstructed magnetization state obtained by activating a single neuron in the hidden layer, illustrating how individual latent variables encode distinct magnetization features. 
    Figure is reproduced with permission from \cite{Kovacs2019Latent}. Copyright 2019 Elsevier.}
    \label{fig:autoencoder_mag}
\end{figure*}

As shown in Figure~\ref{fig:autoencoder_mag}, Kovacs et al. \cite{Kovacs2019Latent} applied convolutional autoencoders to thin-film magnetic elements, achieving a compression ratio of 1024:1. While these latent variables $\mathbf{z}$ do not directly map onto traditional linear spectral modes, they provide a highly efficient nonlinear representation of the magnetic state. By evolving the system dynamics within this 16-dimensional latent space using a second predictor network, the authors accelerated time-domain simulations by orders of magnitude. This approach effectively learns a "reduced-order model" directly from solutions of the Landau-Lifshitz-Gilbert equation, enabling rapid computation of the magnetic response to external fields.

\section{Optimization and Inverse Design: Engineering Functionality}
While Section 4 addressed the inductive problem of extracting physical parameters from data, this section addresses the deductive engineering challenge: designing a physical system to achieve a specific target functionality. In traditional spintronics, device design typically relies on selecting standard geometries (e.g., disks or ellipses) and fine-tuning their dimensions. However, the large geometric design space accessible through modern lithography makes systematic exploration increasingly challenging. Inverse design automates device discovery by treating geometry as trainable parameters. This approach, enabled by differentiable physics, allows physical structures to be optimized using neural-network-like gradients.

\begin{figure*}[h!]
    \centering
    \includegraphics[width=\textwidth]{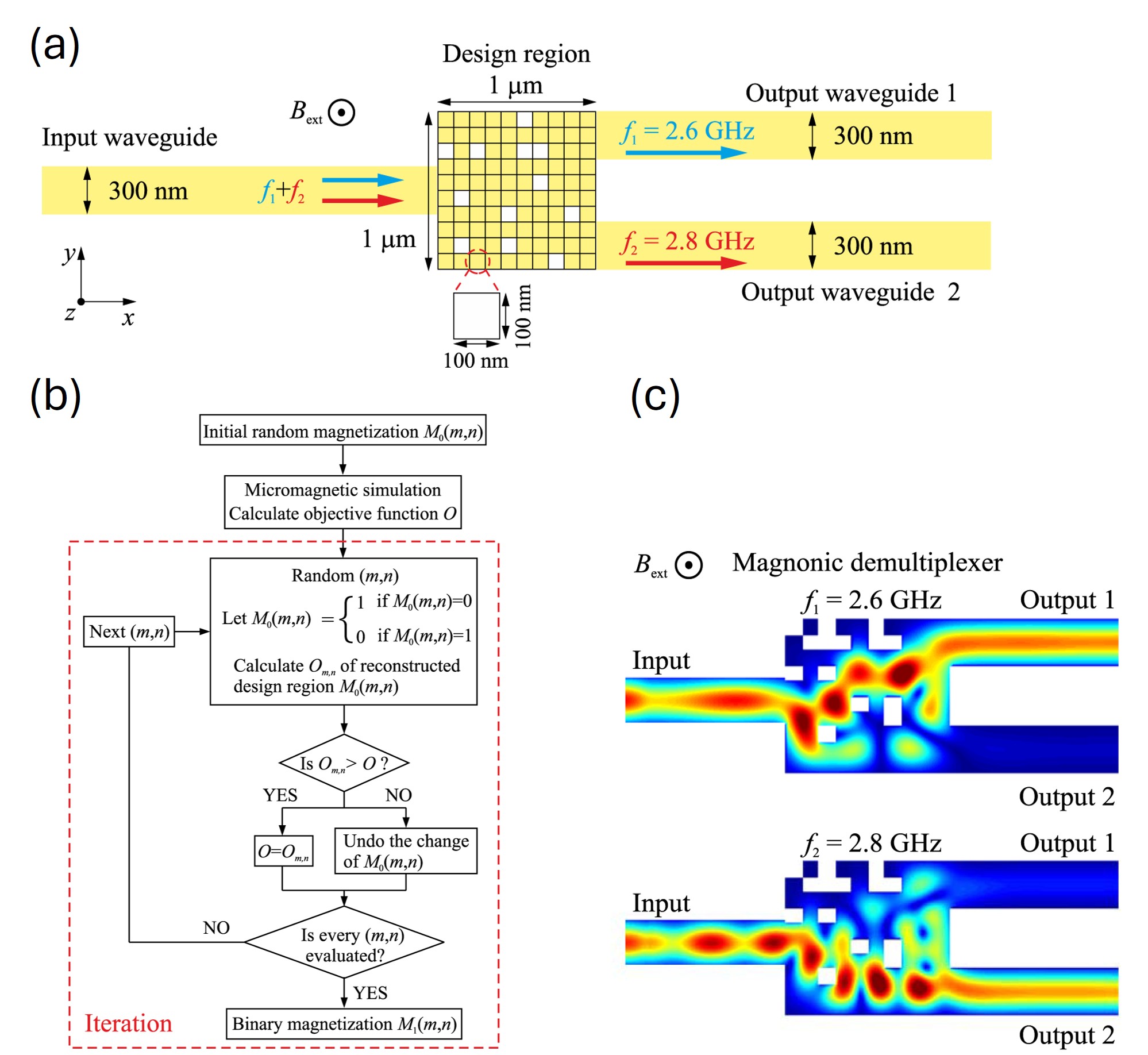}
    \caption{Inverse-designed magnonic frequency demultiplexer and optimization workflow. 
    (a) Device structure consisting of one input waveguide and two output waveguides (width 300~nm) connected through a $1 \times 1~\mu$m$^2$ design region discretized into $10 \times 10$ elements. The yellow regions indicate magnetic material (YIG), while white regions denote removed material. An external magnetic field is applied along the $z$-axis. 
    (b) Optimization procedure using the direct binary search (DBS) algorithm. The flowchart illustrates one iteration of the DBS process, where the magnetization distribution is updated based on the objective function. 
    (c) Working principle of the optimized device, showing spin-wave propagation at different frequencies being directed into separate output waveguides, demonstrating frequency demultiplexing. 
    Figure is reproduced with permission from \cite{InverseMag2021}. Copyright 2021 Author(s), licensed under a Creative Commons Attribution (CC BY) license.}
    \label{fig:magnonic_demux}
\end{figure*}

\subsection{Inverse Magnonics: Topology Optimization of Spin Waves}
Magnonics aims to use spin waves (magnons) for information processing, offering a low-power alternative to CMOS technology. However, designing magnonic circuits is inherently difficult due to the anisotropic nature of spin-wave propagation.

Wang et al. \cite{InverseMag2021} introduced the method of ``inverse-design magnonics'', where device functionality is specified first and a feedback-based computational algorithm determines the optimal design. In Figure~\ref{fig:magnonic_demux}(a), they demonstrated this by discretizing a ferromagnetic area into a grid of binary cells, consisting of either magnetic material or square-shaped voids, to create universal building blocks such as Y-circulators and frequency-dependent demultiplexers. The optimization logic, shown in Figure~\ref{fig:magnonic_demux}(b), utilizes a modified direct binary search (DBS) algorithm to maximize a target function by evaluating magnetization states. The efficacy of this approach is illustrated by Figure~\ref{fig:magnonic_demux}(c), where the resulting non-intuitive scattering structures efficiently steer spin waves with performance exceeding human-designed counterparts.

Recent advances using differentiable micromagnetics, such as NeuralMAG \cite{NeuralMAG2025}, have further accelerated this process. By relaxing binary constraints to continuous density variables $\rho \in [0, 1]$ during topology optimization, gradients can be backpropagated from the output ports through the wave equation directly to the device structure. This approach, often utilizing the adjoint-state method for time-dependent objectives, significantly reduces computational time compared to traditional iterative methods.

A fundamental methodological trade-off exists between combinatorial optimization and gradient-based adjoint approaches. Combinatorial methods such as direct binary search (DBS) evaluate discrete design configurations directly without requiring differentiability, but the number of forward simulations can increase substantially as the design space grows. For example, in the inverse-designed magnonic devices of Wang \textit{et al.}, each DBS iteration required 100 micromagnetic simulations, and several iterations were needed for convergence \cite{InverseMag2021}. Gradient-based adjoint methods instead compute sensitivities with respect to many design variables using a forward solve and a backward adjoint solve, avoiding a separate forward simulation for each design variable \cite{NeuralMAG2025}. For density-based topology optimization, the design variables are often relaxed to continuous densities $\rho(\mathbf{r})$, which can then require filtering, projection, or penalization to obtain manufacturable binary structures \cite{Molesky2018}. These operations can alter the targeted figure of merit and should therefore be incorporated directly into the optimization pipeline.

Moving from synthetic benchmarks to experimental devices also introduces fabrication constraints. Idealized topology-optimization calculations can produce features and boundaries that are difficult to reproduce accurately during nanofabrication. Variations in feature size, edge shape, and material properties can alter spin-wave propagation and reduce the performance predicted for the ideal structure. Fabrication-aware topology optimization, including minimum-feature-size filtering, projection, and robustness to process variations \cite{Molesky2018}, can reduce this discrepancy. Experimental characterization is then needed to determine whether the optimized device retains its intended functionality under realistic fabrication conditions.

\subsection{Co-designing Spintronic Memory (MRAM) for Stochasticity}
In standard Magnetic Random Access Memory (MRAM), the goal is determinism, where a bit must switch reliably ($P \approx 1$) upon application of a current. However, for probabilistic computing and neuromorphic applications, the requirement shifts toward tunable stochasticity, often targeting a switching probability of $P \approx 0.5$ for use in True Random Number Generators (TRNG) \cite{Patel2025}.

\begin{figure*}[h!]
    \centering
    \includegraphics[width=0.95\textwidth]{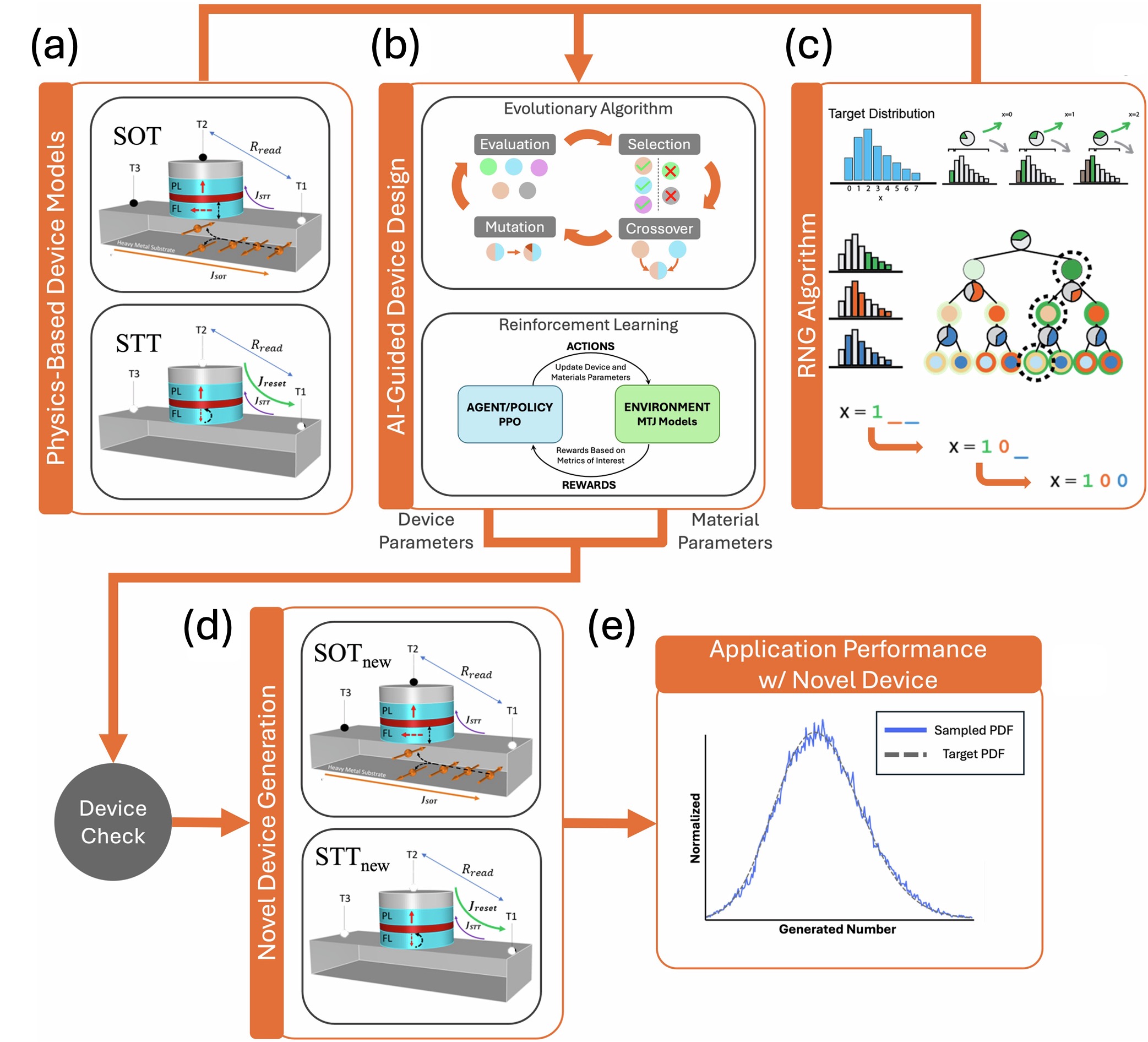}
    \caption{AI-guided framework for device discovery and optimization. 
    (a) Physics-based device models, including spin-orbit torque (SOT) and spin-transfer torque (STT) devices, used to simulate stochastic switching behavior. 
    (b) AI-guided design strategy combining evolutionary algorithms and reinforcement learning to optimize device and material parameters. 
    (c) Random number generation (RNG) algorithm that maps device outputs to target probability distributions. 
    (d) Generation of optimized device configurations, followed by validation through device-level checks. 
    (e) Application performance of the optimized device, demonstrating agreement between the generated and target probability distributions. 
    Figure is reproduced with permission from \cite{Patel2025}. Copyright 2025 Springer Nature.}
    \label{fig:ai_guided}
\end{figure*}

AI-guided device-material co-design frameworks are now utilized to optimize Magnetic Tunnel Junctions (MTJs) for these stochastic regimes. As illustrated in Figure~\ref{fig:ai_guided}, Patel et al. developed a methodology that uses reinforcement learning and evolutionary optimization to navigate the complex parameter space of Spin-Orbit Torque (SOT) and Spin-Transfer Torque (STT) MTJ models~\cite{Patel2025}. By varying key properties such as free-layer thickness and voltage pulse duration, they successfully generated candidate devices that achieve desired probability distributions while minimizing energy consumption. This co-design approach effectively creates the ``probabilistic bits'' (p-bits) necessary for stochastic computing architectures. By embedding stochastic LLG physics into the training environment, the framework ensures the devices operate at the edge of thermal stability while maintaining high energy efficiency.

While macrospin and phenomenological models provide the computational efficiency needed to explore large parameter spaces in device--circuit co-design, they represent current-induced torques through parameterized coefficients, such as spin Hall angles or damping-like and field-like torque efficiencies. As discussed in Section~3, current-induced torques in spintronic devices, particularly low-symmetry van der Waals heterostructures, arise from the underlying electronic structure and nonequilibrium response of the system \cite{Vojacek2024, Medina2024, Medina2026}. Such parameterizations do not capture the microscopic origin of these torques or their dependence on the underlying electronic structure. Connecting device-level stochastic optimization with the multiscale framework discussed in Section~3 could provide a route to incorporating material-specific torque responses from machine-learned Hamiltonians and quantum-transport calculations into device optimization.

\section{Neuromorphic Spintronics: From Software to Hardware}
The convergence of artificial intelligence and spintronics is bidirectional. While the previous sections have focused on how AI enables the modeling and design of magnetic systems, this section considers the inverse direction: the use of spintronic devices as physical substrates for computation. As Moore's law slows and the energy cost of digital AI continues to increase, Physical Neural Networks (PNNs) offer a potential paradigm shift in which the intrinsic nonlinear dynamics of magnetization are harnessed directly for computation.

\subsection{Spintronics as Neuromorphic Hardware}
Conventional Von Neumann architectures are limited by the memory wall and the significant energy cost associated with transferring data between separate memory and processing units \cite{Grollier2020}. Spintronic systems offer an alternative through intrinsic in-memory computing, leveraging the non-volatility and stochastic behavior of magnetic nanostructures.

\begin{figure*}[h!]
    \centering
    \includegraphics[width=\textwidth]{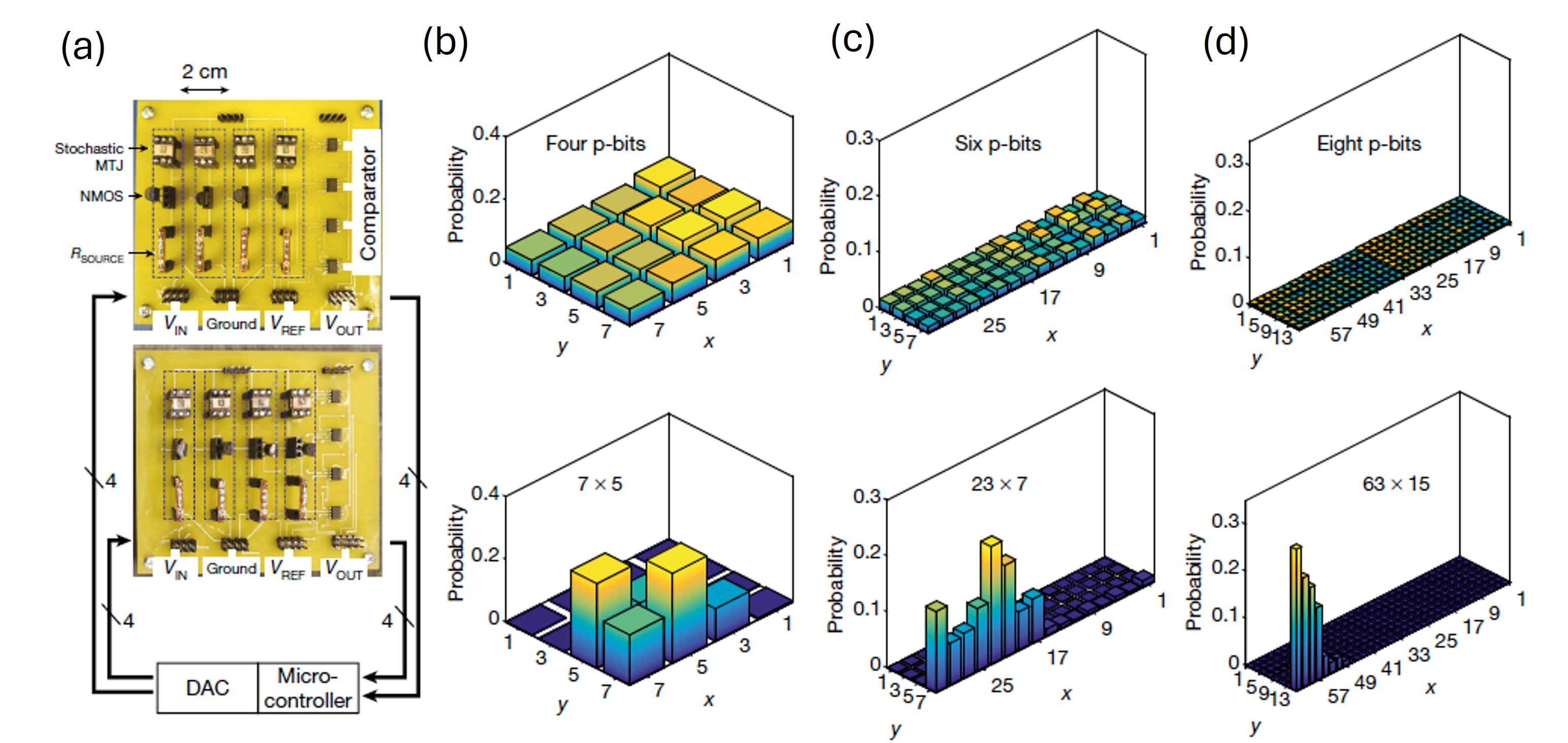}
    \caption{Experimental demonstration of integer factorization using p-bit circuits. 
    (a) Photograph of the printed circuit board implementing an eight p-bit system, interconnected via a microcontroller and a digital-to-analog converter (DAC). 
    (b-d) Probability distributions of system states for different numbers of p-bits, showing uncorrelated (top) and correlated (bottom) behavior during factorization tasks. Results are shown for (b) four p-bits factorizing $35 = 5 \times 7$, (c) six p-bits factorizing $161 = 23 \times 7$, and (d) eight p-bits factorizing $945 = 63 \times 15$. The $x$ and $y$ axes correspond to the factors $X$ and $Y$. Statistics are collected over a 15~s window with more than 2,000 samples, and experiments are repeated to ensure reproducibility. 
    Figure is reproduced with permission from \cite{Borders2019}. Copyright 2019 Springer Nature}
    \label{fig:pbit_factorization}
\end{figure*}

A key building block in this context is the probabilistic bit (p-bit), realized using superparamagnetic Magnetic Tunnel Junctions (MTJs). By reducing the energy barrier to $E_b \approx k_B T$, thermal fluctuations induce random switching between parallel and anti-parallel states \cite{Borders2019, Kaiser2022}. As shown in Figure~\ref{fig:pbit_factorization}, such devices can be assembled into probabilistic computing systems capable of solving tasks such as integer factorization \cite{Borders2019}. The switching probability follows a sigmoidal dependence on the input current, $P \propto \tanh(I_{in})$, making MTJs physically analogous to stochastic binary neurons.

The physical actuation of these stochastic neurons is governed by current-induced torques. While initial implementations utilized spin-transfer torque (STT) \cite{Borders2019}, three-terminal spin--orbit torque (SOT) geometries separate the read and write paths. As discussed in Section~3, microscopic transport calculations can be used to determine material-specific spin and orbital torque responses. In particular, low-symmetry van der Waals heterostructures and orbitronic materials can exhibit unconventional torque components \cite{Vojacek2024, Medina2026}. Incorporating such microscopic torque responses into p-bit models could help evaluate their effects on switching probability, actuation current, and switching dynamics, including field-free operation.

\begin{figure*}[h!]
    \centering
    \includegraphics[width=\textwidth]{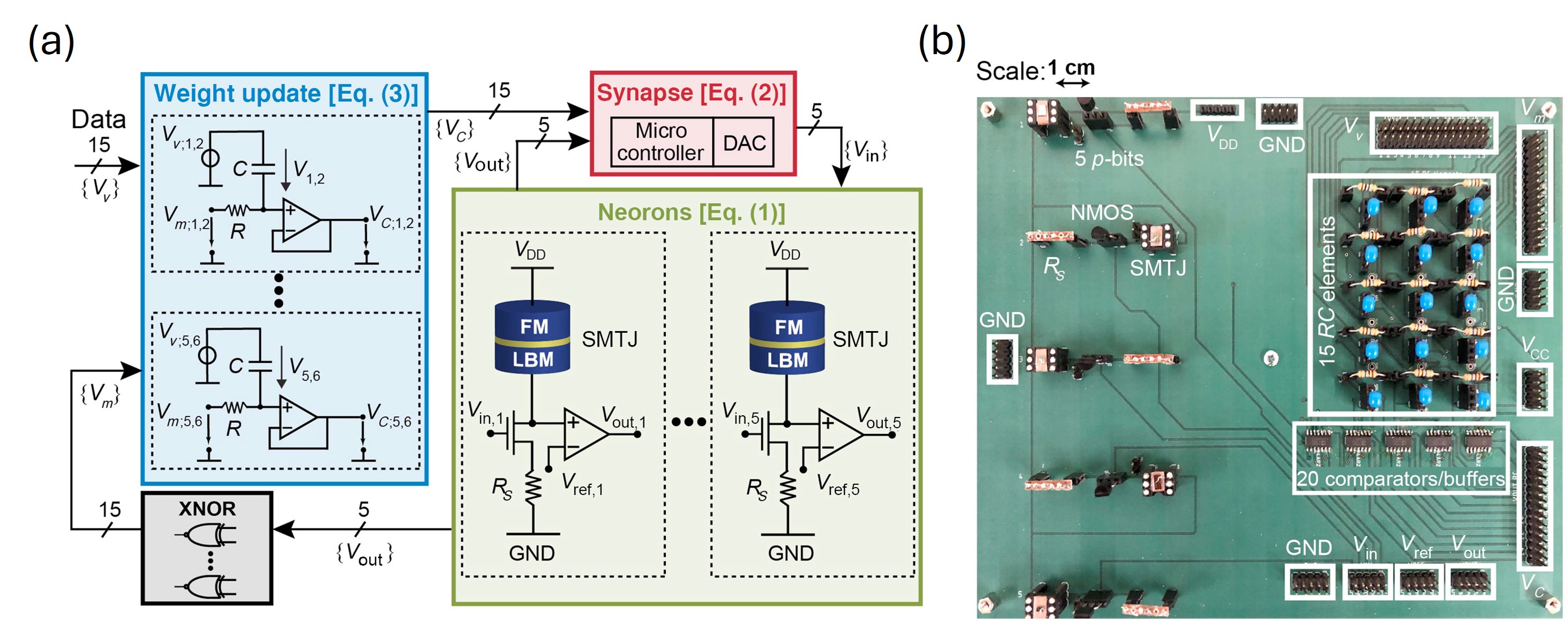}
    \caption{Probabilistic learning circuit based on p-bit networks. 
    (a) Block diagram of the learning architecture, illustrating the interaction between neuron (p-bit) units, weight-update circuitry, and external control. The circuit includes p-bit output voltages $\{V_{\mathrm{out}}\}$, input voltages $\{V_{\mathrm{in}}\}$, synaptic weight voltages $\{V_{i,j}\}$, capacitor voltages $\{V_C\}$, p-bit correlation voltages $\{V_m\}$, and data-driven correlation voltages $\{V_v\}$. 
    (b) Photograph of the printed circuit board implementing the system with five p-bits, each composed of a stochastic magnetic tunnel junction (SMTJ), an NMOS transistor, and a source resistor $R_S$. The circuit further includes 15 RC elements and 20 operational amplifiers (five comparators and 15 buffers). The p-bits are interconnected through the RC network as shown in (a). 
    Figure is reproduced from \cite{Kaiser2022}. Copyright 2022 Author(s), licensed under a Creative Commons Attribution (CC BY) license.}
    \label{fig:prob_learning_circuit}
\end{figure*}

As the diversity of these spintronic neuromorphic platforms continues to expand, establishing standardized performance metrics becomes increasingly important. The technical review by Kurebayashi et al.~\cite{kurebayashi-2026} highlights several key hardware metrics. These include the energy per synaptic operation, estimated to be as low as 10~fJ for 20 nm MTJ RF synapses. The review also reports throughput efficiencies reaching 405~tera operations per second per watt (TOPS/W) in MTJ neural network accelerators. For reservoir computing architectures such as STNO systems, task independent metrics are also important. Memory capacity (MC) and nonlinearity (NL) are widely used to evaluate intrinsic computational capability and temporal information processing capacity.

\subsection{NeuroPDE: Solving Differential Equations in Hardware}
\begin{figure*}[h!]
    \centering
    \includegraphics[width=\textwidth]{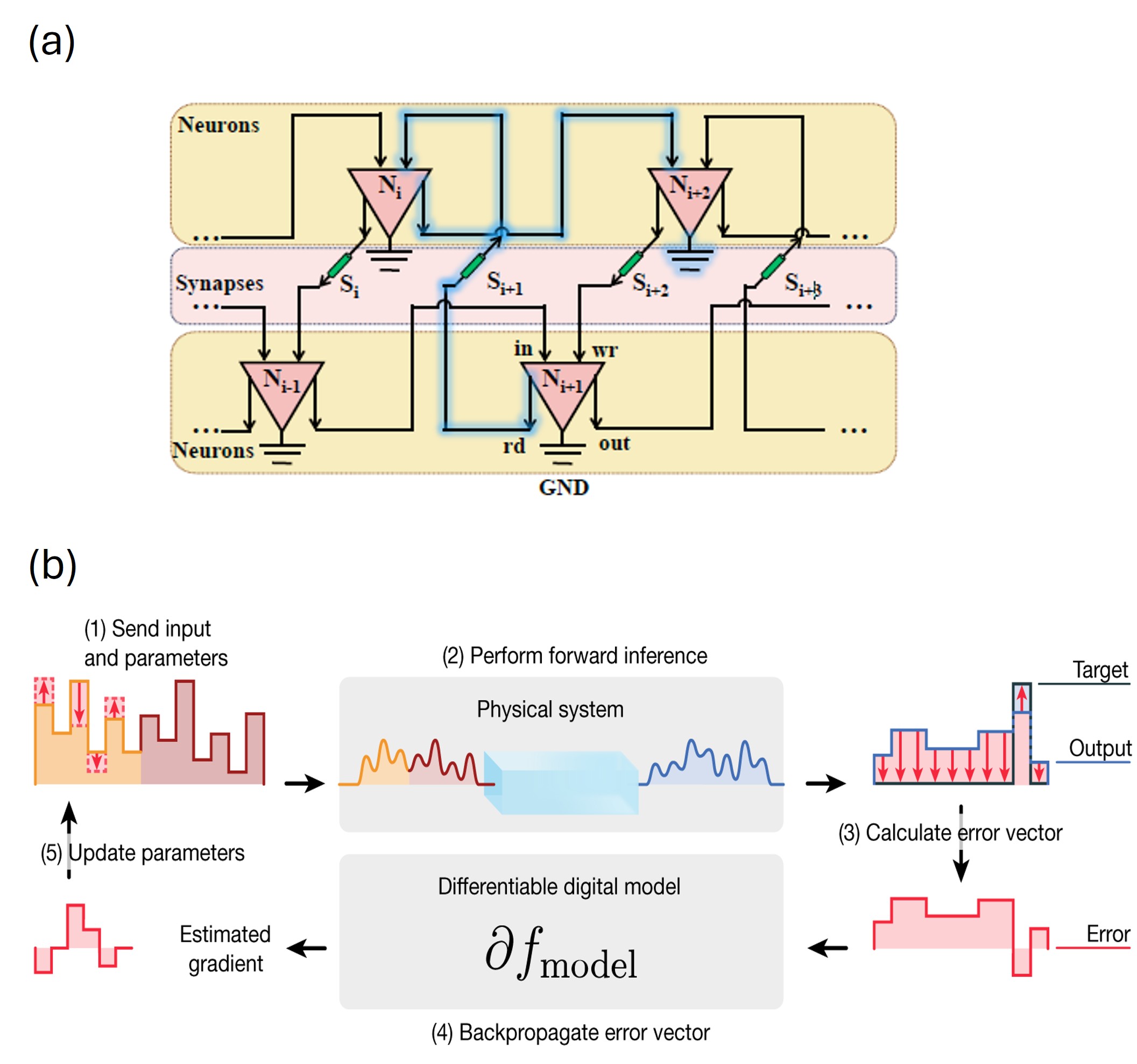}
    \caption{
     (a) NeuroPDE architecture illustrating neuron–synapse organization, where neurons are arranged by parity and interconnected through synaptic elements, enabling signal propagation between neighboring units. 
     (b) Physics-aware training (PAT) framework, a hybrid in situ–in silico approach in which forward inference is performed by the physical system, while gradients are estimated using a differentiable digital model for parameter updates via backpropagation. This approach enables robust training in the presence of modeling errors and physical noise. Panel (a) is reproduced from \cite{NeuroPDE2025}. Copyright 2022 IEEE. Panel (b) is reproduced from \cite{Wright2022}. Copyright 2022 Author(s), licensed under a Creative Commons Attribution (CC BY) license.}
    \label{fig:neuropde_pat}
\end{figure*}

A notable application of spintronic stochasticity is the NeuroPDE architecture, which leverages the intrinsic randomness of MTJs to solve Partial Differential Equations (PDEs) via Monte Carlo methods \cite{NeuroPDE2025}. While conventional grid-based solvers suffer from the curse of dimensionality, the Feynman-Kac formalism allows certain PDEs to be expressed as expectation values over stochastic processes. The hardware implementation, illustrated in Figure~\ref{fig:neuropde_pat}(a), arranges neurons to emulate Markov chain random walks directly in spintronic-ferroelectric circuits. In this system, MTJs act as stochastic neurons generating probabilistic transitions, while ferroelectric tunnel junctions (FTJs) store continuous weights representing domain boundaries and potential fields. By utilizing hardware-intrinsic thermal perturbation instead of CMOS-based pseudo-random number generators, NeuroPDE achieves execution speedups of up to $315\times$ and energy savings of up to $29.8\times$ over advanced neuromorphic chips like Loihi.

Adaptive spintronic optimization architectures have also been advanced through the Adaptive Ising Machine (AIM) \cite{raimondo-2026}. In this framework, biharmonic driving of spin torque nano oscillators enables continuous tuning between deterministic phase locking and stochastic phase fluctuations. By controlling the balance between these two dynamical regimes, the AIM unifies oscillator based and probabilistic Ising machine operation within a single hardware platform. This adaptive behavior provides an efficient approach for solving combinatorial optimization problems such as Max SAT and Max Cut, allowing the system to escape local minima that often trap strictly deterministic machines.

\subsection{Physics-Aware Training}
A key challenge in physical neural networks is the absence of an intrinsic backward pass for gradient computation. Physics-Aware Training (PAT) addresses this limitation through a hybrid learning framework that combines physical forward inference with a differentiable digital model for backpropagation, as illustrated in Figure~\ref{fig:neuropde_pat}(b) \cite{Wright2022}.

In this approach, input data is first processed by the spintronic hardware, capturing the true physical response, including noise and device non-idealities. A digital twin is then used to estimate gradients and update controllable parameters. This hybrid loop enables optimization directly in the physical parameter space while maintaining compatibility with gradient-based learning.

By incorporating real device behavior into the training process, PAT allows models to adapt to hardware imperfections and stochastic effects, enabling robust learning in complex spintronic systems. Demonstrations have shown successful applications in tasks such as vowel recognition and image classification \cite{Wright2022}. The effectiveness of this approach depends on the fidelity of the digital twin and the stability of hardware-in-the-loop optimization, both of which remain areas of ongoing research.

Despite these experimental demonstrations, scaling physical spintronic networks from board-level prototypes to integrated systems presents significant hardware challenges. Current proofs of concept typically employ a small number of discrete devices interfaced with external CMOS control electronics, such as the 5--8 p-bit circuits in Figures~\ref{fig:pbit_factorization} and~\ref{fig:prob_learning_circuit}. In larger arrays, device-to-device variability can affect switching behavior. Variations in tunnel barrier thickness and free-layer anisotropy can broaden distributions of switching thresholds and relaxation times. The accuracy of PAT also depends on how well the digital twin tracks changes in the physical device. These changes can result from Joule heating, thermal fluctuations, and device aging. Addressing these non-idealities will require robust device-level co-design (Section~5), in situ calibration, and hardware-aware training. These considerations also highlight the need to distinguish experimentally demonstrated small-scale prototypes from prospective large-scale neuromorphic architectures.

\section{Conclusion and Future Directions}
The intersection of Artificial Intelligence and Spintronics fundamentally reshapes the scientific discovery pipeline. As detailed in this review, the field has transitioned from an era of simulation to understand toward a new paradigm of learning to design \cite{Raissi2019, Karniadakis2021}. Rather than replacing established numerical solvers, physics-informed neural networks and differentiable simulators complement traditional finite-difference and finite-element methods. They provide gradient-based frameworks for inverse problems, parameter estimation, and device optimization \cite{NeuralMAG2025, PhyGeoNet2021}. Machine learning can also connect multiple stages of multiscale modeling, from atomistic structural relaxation and equivariant electronic Hamiltonians to nonequilibrium quantum transport and collective spin dynamics \cite{DeepH2026, Medina2026}. Furthermore, data-driven methods enable the inverse design of magnonic and spintronic devices, including non-intuitive geometries and material configurations optimized for specific performance metrics \cite{InverseMag2021, Patel2025}. Finally, the loop is closed as spintronic devices themselves, by exploiting the stochastic switching of MTJs and the non-linear dynamics of skyrmions, become the hardware substrate for the next generation of physical neural networks and stochastic solvers \cite{Borders2019, Grollier2020, NeuroPDE2025}.

Building on these advances in physics-informed modeling, recent developments point to a broader shift toward AI-assisted scientific discovery. Large language models have been used to extract semantic relationships from the literature and construct concept graphs, enabling the identification of previously unexplored connections and the prediction of new research directions \cite{marwitz-2026}. In parallel, machine-learning-based inverse design has evolved into a unified methodological framework encompassing topology optimization, direct inverse mapping, and hybrid forward--inverse schemes \cite{lin-2026}. More broadly, domain-adapted transformer architectures are increasingly bridging materials informatics and large-scale data-driven reasoning \cite{zhang-2025}. Beyond data driven modeling and informatics, recent work has also emphasized the importance of efficient hardware implementations for next generation AI systems. Standardized performance metrics, such as those proposed by \cite{kurebayashi-2026}, will be essential for evaluating energy efficiency, computational throughput, and scalability in hybrid spintronic CMOS platforms. In parallel, adaptive architectures such as the AIM \cite{raimondo-2026} show that physical stochasticity can serve not merely as noise, but as a tunable computational resource for optimization and probabilistic inference.

\subsection{Overcoming Computational and Physical Bottlenecks}
Despite these advances, several challenges remain before PINNs can be used routinely alongside conventional numerical solvers. A fundamental distinction must be made between training and inference costs. Forward inference with a trained neural surrogate can be rapid, but training a network for dynamic PDEs may require extensive optimization iterations and can exceed the cost of direct numerical integration for a single trajectory. Furthermore, models validated on synthetic data and interpolated parameter regimes can degrade substantially when extrapolated to unseen physical regimes or experimental conditions not represented during training.

A primary challenge is the stiffness barrier inherent in time-domain simulations. The LLG equation describes dynamics spanning femtoseconds for exchange interactions to nanoseconds for domain wall motion, which leads to ill-conditioned loss landscapes where gradients from fast dynamics dominate and prevent convergence \cite{wang-2021}. Future progress relies on the development of implicit-time PINNs or hybrid architectures where time-stepping is handled by stable numerical integrators, such as Backward Differentiation Formulas, while spatial derivatives are resolved by neural networks. 

Additionally, the spectral bias of neural networks remains a key challenge, as these models act as low-pass filters that smooth sharp magnetic transitions such as domain walls or atomistic skyrmions \cite{Rahaman2019}. The broader adoption of Fourier Feature Networks may help resolve these nanoscale oscillations by mapping input coordinates into a high-dimensional feature space before processing \cite{Tancik2020}. Furthermore, the scarcity of three-dimensional vector tomography data continues to limit inverse modeling efforts. Future progress may rely on generative AI and diffusion models trained on synthetic micromagnetic data to reconstruct plausible 3D magnetic structures from sparse 2D projections, providing a physics-constrained prior for tomographic reconstruction\cite{Kovacs2019Latent}.

\subsection{Automated Discovery and Optimization of Topological Textures}
The stabilization of topological textures such as skyrmions and hopfions depends delicately on the interplay of exchange, Dzyaloshinskii-Moriya Interaction (DMI), and anisotropy energies \cite{moreau-luchaire-2016, kent-2021}. Identifying narrow stability windows in multi-dimensional parameter spaces where these textures remain robust at room temperature is an optimization task beyond traditional trial-and-error methods. Physically, Kent et al. \cite{kent-2021} demonstrated the stabilization of 3D hopfions by tailoring perpendicular magnetic anisotropy (PMA) in $[Ir/Co/Pt]_n$ heterostructures. 

Future frameworks will use PINN-based energy minimization to automate solutions to the underlying micromagnetic equations for these complex systems \cite{Kovacs2022, Schaffer2023}. AI-facilitated discovery using reinforcement learning and evolutionary algorithms is already being applied to perform high-throughput inventories of the magnetic phase space. By replacing manual parameter sweeps with automated search algorithms, these frameworks accelerate the identification of non-intuitive material recipes that support robust topological states at room temperature \cite{Cao2025, Gubernatis2018}.

\subsection{The Autonomous Laboratory: LLM Multi-Agents and MCP Integration}
A major frontier in this field is the development of the self-driving laboratory. Inspired by the success of Large Language Models (LLMs) in materials science, foundation models and agentic workflows are being explored for magnetic materials discovery \cite{DeepH2026, tang-2026}. To harness these tools effectively, it is essential to distinguish between literature mining, workflow orchestration, autonomous laboratory experimentation, and validated predictive physics. Large language models and agentic frameworks primarily excel at semantic concept extraction and workflow coordination. For instance, the TopoMAS framework demonstrates how a multi-agent system can orchestrate the materials discovery pipeline, from theoretical inference and crystal structure generation to first-principles validation \cite{TopoMAS2024}.

The integration of the Model Context Protocol (MCP) provides a powerful interface for such AI agents \cite{Anthropic2024MCP}. By separating data connectivity from the underlying LLM, MCP enables agents to autonomously connect to virtual experimental environments or real synchrotron X-ray sources to identify reference reflections and update crystal orientations in real time \cite{Chen2025Agentic}. However, autonomous scientific workflows must be approached with realistic expectations regarding model capabilities and reliability. Language-based models are susceptible to hallucinations, lack intrinsic physical conservation laws, and cannot replace rigorous electronic-structure or transport simulations. Downstream deployment requires rigorous tracking of data provenance, assessment of uncertainty propagation across agentic loops, and human-in-the-loop oversight to ensure experimental safety and physical validity.

\subsection{Physics-Informed Approaches for Quantum Spin Systems}

As spintronic devices approach the single-nanometer regime, classical micromagnetics increasingly requires supplementation by quantum descriptions of spin dynamics. Hybrid quantum–classical learning frameworks offer a potential pathway forward. Recent studies have introduced Trainable Embedding Quantum PINNs (TE-QPINNs), which encode differential equations into quantum circuits using Variational Quantum Algorithms \cite{Berger2025}. 

To model these dynamics, the framework aims to solve the Lindblad master equation for open quantum spin systems. This equation incorporates both coherent Hamiltonian evolution and dissipative environmental interactions \cite{DeLima2026Inverse}. Unlike classical PINNs that describe a single macroscopic magnetization vector $\mathbf{m}$ on a unit sphere, TE-QPINNs utilize a classical feedforward neural network to generate trainable feature maps for angle encoding within a Parameterized Quantum Circuit (PQC). This mechanism allows the density matrix to be represented as a ``quantum superstate'' in an augmented Hilbert space. As a result, quantum decoherence, including the decay of off-diagonal density-matrix elements, can be incorporated directly into the learning dynamics together with dissipation arising from non-unitary jump operators. By bridging the gap between semi-classical models and fully quantum excitations, TE-QPINNs offer a promising framework for simulating spintronic phenomena where quantum purity and entanglement play an important role.

\section*{Acknowledgements}
F Z and H Y acknowledge the National Natural Science Foundation of China (Grant No. T2495212), the Pioneer R\&D Program of Zhejiang Province (Grants No. 2026C01007), and the National Key Research and Development Program of China (Grants No. 2022YFA1405100). A M acknowledges support by France 2030 government investment plan managed by the French National Research Agency under grant reference PEPR SPIN – [SPINTHEORY] ANR-22-EXSP-0009 and [SUPERSPIN] ANR-24-EXSP-0012. Z C thanks the Australian Research Council (Grant No. DP210101436) for support.

\bibliographystyle{iopart-num}

\bibliography{ref}

\end{document}